\documentclass[%
 reprint,
 superscriptaddress,
nofootinbib,
 amsmath,amssymb,
 aps,
prd,
]{revtex4-2}

\usepackage{graphicx}
\usepackage{dcolumn}
\usepackage{bm}
\usepackage{wrapfig}
\usepackage{enumitem}
\usepackage{amsmath,stackengine}
\allowdisplaybreaks
\usepackage{amssymb}
\usepackage{array}
\usepackage{marginnote}
\usepackage{comment}
\usepackage{url}
\usepackage{esint}
\usepackage{multirow}
\usepackage[caption=false]{subfig}
\usepackage[dvipsnames]{xcolor}
\usepackage{tikz}
\usetikzlibrary{arrows.meta}

\usepackage{mathtools}
\usepackage{listings}
\usepackage[colorlinks, allcolors=NavyBlue]{hyperref}
\usepackage{units}
\usepackage{pgfplots}
\pgfplotsset{compat=1.9, , every axis/.append style={font=\scriptsize}}
\usepackage{xspace}
\usepackage{mathrsfs}
\usepackage{physics}
\usepackage{tensor}
\usepackage[normalem]{ulem}

\newcommand{\mb}{\mathbf}

\newcommand{\eps}{\epsilon}
\newcommand{\lam}{\lambda}
\newcommand{\bb}{\bar\beta}

\DeclareMathOperator{\diag}{diag}

\begin{document}

\title{Polar perturbations of relativistic elastic stars with background shear}

\author{Brandon B. Le}
\email{sxh3qf@virginia.edu}
\affiliation{
Department of Physics, University of Virginia, Charlottesville, VA 22904, USA
}

\author{Shu Yan Lau}
\affiliation{Department of Physics, Montana State University, Bozeman, MT 59717, USA}

 \author{Siddarth Ajith}
\affiliation{
Department of Physics, University of Virginia, Charlottesville, VA 22904, USA
}

\author{Kent Yagi}
\affiliation{
Department of Physics, University of Virginia, Charlottesville, VA 22904, USA
}

\date{\today}

\begin{abstract}
    Gravitational-wave asteroseismology provides a unique probe of the internal structure of relativistic stars through their pulsation spectra. In particular, certain regions of relativistic stars may exist in a solid phase, such as neutron-star crusts or crystalline quark matter in their interiors. Solid matter in compact stars can contain shear stresses even in equilibrium, yet relativistic oscillation calculations almost always assume an unsheared background. We develop a framework for polar perturbations in stars with background shear and the resulting pressure anisotropy. Using a quasi-Hookean equation of state, we derive coupled equations for the material displacement, stress perturbations, and metric perturbations in general relativity. Applying this framework to stars composed of crystalline quark matter, we follow fundamental ($f$-), pressure ($p$-), and shear ($s$-)modes between sheared and unsheared elastic configurations. Background shear changes the density profile and stellar mass, but its effect on frequency shifts depends strongly on the mode. At intermediate background shear, $f$- and nearby $s$-modes can shift in opposite directions relative to their unsheared counterparts despite an increased mean density. Increasing the crystalline pairing gap also increases the $f$-mode frequencies, as well as producing an approximately linear increase in the spacing of higher $s$-modes. These results show how background shear shapes the oscillation spectra of compact stars through changes in their equilibrium structure and elastic response.

\end{abstract}

\maketitle

\tableofcontents

\section{Introduction}

Observations of relativistic stars, such as neutron stars, quark stars, and hybrid stars, offer us a way to study matter under extreme conditions that cannot be created by experiments on Earth. Radio timing of massive pulsars~\cite{Antoniadis:2013pzd, NANOGrav:2019jur}, X-ray measurements~\cite{Raaijmakers:2021uju, Yunes:2022ldq, Choudhury:2024xbk}, and gravitational wave observations of binary neutron star mergers~\cite{LIGOScientific:2018cki, Chatziioannou:2020pqz} constrain the equation of state of dense matter through neutron star observables such as stellar masses, radii, and tidal deformabilities.

Relativistic stellar seismology provides another means of investigating this internal physics. The coupling between matter and spacetime perturbations allows nonradial oscillations to emit gravitational waves, giving radiating modes with complex frequencies, known as quasinormal modes. The formulations of Lindblom and Detweiler established a framework for calculating polar modes of fluid stars~\cite{Lindblom:1983ps, Detweiler:1985zz}, and subsequent work demonstrated how mode frequencies and damping times could constrain stellar masses and radii, including empirical relations between the fundamental ($f$-)mode frequency and the mean density~\cite{Andersson:1997rn, Benhar:2004xg, Chirenti:2015dda, Pradhan:2022vdf}. Relations that are approximately independent of the equation of state also connect $f$-mode frequencies and damping rates to stellar mass and moment of inertia~\cite{Lau:2009bu}, and the frequencies to tidal deformability~\cite{Chan:2014kua}~(see Ref.~\cite{Yagi:2016bkt} for a comprehensive review on universal relations for neutron stars). These relations are derived for fluid stars, whose oscillations do not include elastic restoring forces, but in stars containing solid matter, shear stresses introduce shear modes and can shift the frequencies of the fundamental and pressure modes~\cite{Lau_2018}.

Solid matter may exist inside relativistic stars and could extend over a substantial fraction of their interior. Shear stresses can alter both the structure of a compact star and the frequencies at which it oscillates. If dense matter forms a solid, these stresses may be already present in equilibrium, influencing how the star responds to perturbations. 

Crystalline color-superconducting quark matter is a candidate for solid matter that could extend over a substantial fraction of a compact star. In this proposed phase of deconfined quark matter, the pairing condensate varies periodically in space~\cite{Alford:2007xm, Anglani:2013gfu}. Mannarelli \textit{et al.} found that candidate crystalline phases can have shear moduli substantially larger than those of neutron star crusts~\cite{Mannarelli:2007bs}, the consequences of which have been studied in several settings. For a hybrid star with a crystalline quark core, Lin found that torsional-mode frequencies depend on both the pairing gap and the size of the elastic core~\cite{Lin:2013nza}. Lau \textit{et al.} showed that elasticity can noticeably change the tidal deformability of a solid quark star, while a fluid envelope can screen the effect of an elastic core in a hybrid star~\cite{Lau_2017, Lau_2019}. More recently, Dong \textit{et al.} found that background shear in a quark core can increase the maximum mass of a hybrid star relative to unsheared models~\cite{Dong:2024lte}, and Yip \textit{et al.}~\cite{Yip:2025uzd} studied its effect on relations between the moment of inertia, tidal deformability, and spin-induced quadrupole moment of hybrid and quark stars using an effective description based on pressure anisotropy~\cite{Yagi:2015hda}. These results motivate examining how shear already present in equilibrium changes the polar oscillation spectrum of an elastic star.

The influence of elasticity on stellar oscillations has been well studied in the literature. Newtonian calculations by McDermott \textit{et al.} identified shear modes in stars with solid crusts~\cite{McDermott1988}, and Finn developed a relativistic treatment of polar nonradial pulsations with crust elasticity~\cite{Finn_1990}. Kr\"uger \textit{et al.} then combined crust elasticity with thermal effects and composition gradients in a relativistic oscillation framework~\cite{Kruger_2015}. Other studies have examined static tidal deformations of elastic crusts~\cite{Gittins_2020}, their dynamical tidal response~\cite{Passamonti:2020fur}, and more recently, the mode spectrum and tidal excitation of stratified stars with solid crusts in general relativity~\cite{Gao:2025aqo}. These works demonstrate that elastic stresses are important for both free oscillations and the response to an external gravitational field.

Many of these calculations assume that the solid regions of the star are unsheared in equilibrium, with shear stresses arising only when the star is perturbed~\cite{Finn_1990, Kruger_2015, Gao:2025aqo, Penner_2011, Lau_2017, Gittins_2020}. In these models, the shear modulus enters the perturbation equations via the Hookean relation, but the equilibrium pressure is isotropic. However, relativistic elasticity also admits spherically symmetric equilibria with nonzero background shear and unequal radial and tangential pressures~\cite{Karlovini_2002, Karlovini_2005, Alho_2022, Alho_2024, Rocha_2025}, for which radial and axial perturbations have been formulated~\cite{Karlovini:2003xi, Karlovini_2007}. As pointed out in Refs.~\cite{Carter_1972, Finn_1990}, background shear should in general exist in high-pressure environments like compact stars, but its effect in the neutron star crust should be insignificant, as the rigidity is much smaller than the bulk modulus. However, background shear may have a noticeable effect in solid quark stars due to their much larger shear modulus. A corresponding treatment of polar oscillations must then account for how background shear modifies both the equilibrium structure and the elastic response to perturbations. Specifically, the pressure anisotropy changes the equilibrium density and pressure profiles, while the stresses generated by a given displacement depend on the shear already present in the star. 

Phenomenological models of pressure anisotropy already illustrate its strong influence on the polar oscillation spectrum. Calculations in the Cowling approximation found shifts in the $f$- and $p$-mode frequencies as the anisotropy was varied~\cite{Doneva:2012rd}, and calculations in full general relativity have since shown that anisotropy can modify $f$-mode frequencies and damping times in neutron stars and quark stars~\cite{Mondal:2023wwo, Mondal:2025ixk}, affect $w$-mode frequencies~\cite{Yu:2026vbd}, and, for some anisotropy prescriptions, render $p$-modes unstable~\cite{Lau:2024oik}. The so-called anisotropic equations of state employed in these previous works to describe the anisotropic stress depend explicitly on the metric components (and/ or spatial coordinates) and are specified only for spherically symmetric configurations (e.g., Refs.~\cite{Bowers_1974, Horvat_2010}). To derive the nonradial oscillation equations, these works make further assumptions about how anisotropic stress perturbs outside spherical geometry, without first-principles derivations or reliance on matter properties. Recent studies by Cadogan and Poisson \cite{Cadogan_2024, Cadogan_2024a, Cadogan_2024b} have pointed out this problem with these phenomenological anisotropy models and proposed a self-consistent equation of state for relativistic anisotropic fluids inspired by the physical properties of nematic liquid crystals. As we have noted above, elasticity also provides a source of anisotropic stress derived from the thermodynamics of solid materials. Studying the nonradial oscillations of elastic stars therefore provides a physical example derived from the underlying material properties, which is useful for comparisons with the former results from the phenomenological models.

In this paper, we formulate linear polar perturbations of static, spherically symmetric elastic stars with background shear in full general relativity for the first time. We employ the quasi-Hookean equation of state proposed in ~\cite{Karlovini_2002} to describe the elastic stress, which extends beyond the Hookean relation describing small deformations about the shear-free state. We derive the equilibrium and perturbation equations, construct regular central solutions, and match the interior solution to the exterior Zerilli function. To study the influence of background shear, we construct an interpolation between sheared and unsheared stellar equilibria by varying the material space metric. We recompute the equilibrium throughout this interpolation while keeping the bulk equation of state and the formula for the shear modulus unchanged, so that the unsheared endpoint has a nonzero shear modulus and remains elastic. The interpolation also allows us to verify that our formalism reduces smoothly to those of previous works assuming an unsheared background. We apply the framework to stars composed entirely of crystallized quark matter, using a modified MIT bag model for the bulk equation of state~\cite{Alford:2004pf} and an effective isotropic shear modulus based on calculations by Mannarelli \textit{et al.}~\cite{Mannarelli:2007bs}. We then examine how background shear, the pairing gap, and the bulk equation of state parameters affect the equilibrium structure and $\ell = 2$ polar oscillation spectrum of these crystalline quark stars.

The remainder of this paper is organized as follows. In Sec.~\ref{sec:elastic_theory}, we review relativistic elasticity and introduce the quasi-Hookean equation of state. In Sec.~\ref{sec:background_model}, we present the background equations for a spherically symmetric elastic star and describe the interpolation between the sheared and unsheared equilibria. In Sec.~\ref{sec:perturbation}, we derive the linear polar perturbation equations and show how they reduce to the known equations in the unsheared limit. In Sec.~\ref{sec:stellar_model}, we describe the crystalline quark star model and the numerical methods we use to identify and track its oscillation modes. In Sec.~\ref{sec:results}, we present our results, examining how the equilibrium structure and mode frequencies depend on background shear, the pairing gap, and the bulk equation of state. Finally, we summarize our findings and discuss extensions in Sec.~\ref{sec:conclusions}. 

Throughout this paper, lowercase Latin indices denote spacetime coordinates, Greek indices denote 3D spatial coordinates, and uppercase Latin indices denote coordinates on the 2-sphere. Unless otherwise specified, we employ the geometrized unit system with $G = c = 1$.

\section{Elastic theory}
\label{sec:elastic_theory}

In this section, we provide a brief review of the elastic theory involved in our formulation. We follow the mathematical framework for relativistic elasticity by~\cite{Carter_1972}, and employ the nonlinear stress-strain relation proposed by~\cite{Karlovini_2002} (see also~\cite{Karlovini_2005} for the corrigendum) to determine the stress-energy tensor of a perfect solid. This is a specific form of the quasi-Hookean equation of state introduced in~\cite{Carter_1972} (see also~\cite{Alho_2024a} for a review of various elasticity models).

\subsection{Description of deformations}

The deformation with respect to a relaxed reference state is described by two tensor objects, $h_{ab}$ and $k_{ab}$. The relativistic left Cauchy-Green deformation tensor $h_{ab}$ encodes the spatial configuration of the solid particles in their local rest frames \cite{Carter_1972}:
\begin{align}
    h_{ab} = g_{ab} + u_a u_b,
\end{align}
where $g_{ab}$ is the metric tensor and $u^a$ is the four velocity. Notice that $h_{ab}$ is also the projection orthogonal to $u^a$. 

The relaxed state is encoded in the tensor $k_{ab}$. To focus on its physical interpretation, we directly introduce it in an orthonormal basis formed by its eigenvectors $\{e_{\mu a}\}$, with spatial index $\mu = 1,2,3$, and requiring $e_{\mu a} u^a = 0$ \cite{Karlovini_2002}:
\begin{align}
    k_{ab} = \sum_{\mu=1}^{3} n_\mu^2 e_{\mu a} e_{\mu b}.
\end{align}
The basis vectors represent the principal deformation axes. Meanwhile, orthonormality implies 
\begin{align}
    g_{ab} = -u_a u_b + \sum_{\mu=1}^{3} e_{\mu a} e_{\mu b}\, \, \Longrightarrow \, h_{ab} = \sum_{\mu=1}^{3} e_{\mu a} e_{\mu b}\,.
\end{align}
The square roots of the eigenvalues of $k_{ab}$, $n_\mu$, can be interpreted as the linear number densities, i.e., the number of particles per unit length along a principal direction. The number density $n$ is given by $n = n_1n_2n_3$. Note that $k_{ab}$ is a material constant, such that its Lagrangian perturbation vanishes\footnote{We adopt the convention of Lagrangian perturbation in ~\cite{Friedman_1975} for tensor quantities.}, namely $\Delta k_{ab} = 0$, as it represents the relaxed reference state.

With the above setup, we can see that a local deformation can be represented by the Lagrangian strain tensor, defined by one-half of the difference between the two states \cite{Carter_1972}: 
\begin{align}
    \epsilon_{ab} &= \frac{1}{2}\left(h_{ab} - n_0^{-2/3} k_{ab}\right), \nonumber\\
    &= \frac{1}{2}\sum_{\mu=1}^{3} \left(1-\frac{n_\mu^2}{n_0^{2/3}}\right) e_{\mu a} e_{\mu b}. \label{eq:Lagrangian_strain}
\end{align}
Note that a conformal scaling, $n_0^{-2/3}$, is introduced for the relaxed state, with $n_0$ being the particle number density in the relaxed state.
It is clear from Eq.~\eqref{eq:Lagrangian_strain} that a non-zero strain is given by the deviation of $n_\mu$ from $n_0^{1/3}$ in the principal directions. A shear strain tensor (non-volume change) can be similarly defined as \cite{Carter_1972}
\begin{align}
    s_{ab} = \frac{1}{2}\left(h_{ab} - n^{-2/3} k_{ab}\right).
\end{align}

For small deformations about the relaxed state, the Lagrangian change in $s_{ab}$, $\Delta s_{ab}$, is simply the trace-free part of $\Delta \epsilon_{ab}$ ($\equiv \Delta h_{ab}/2$), given by
\begin{align}
    \Delta s_{ab} =& \frac{1}{2}\left(\Delta h_{ab}-\frac{1}{3}h_{ab} h^{cd} \Delta  h_{cd}\right) \nonumber\\*
    =& \frac{1}{2}\left(h^c{}_ah^d{}_b-\frac{1}{3}h_{ab} h^{cd}\right) \Delta g_{cd}\,,
\end{align}
which reduces to the shear strain tensor commonly applied to the Hookean relation within linear elasticity \cite{Carter_1975, Andersson_2021}. The quasi-Hookean equation of state we employ, however, will be expressed in terms of $k_{ab}$ (and $g_{ab}$). Therefore, the strain tensors introduced in this subsection, $\epsilon_{ab}$ and $s_{ab}$, will not be explicitly used in the following.

\subsection{Quasi-Hookean relation}

In this paper, we employ the quasi-Hookean equation of state given by Ref.~\cite{Karlovini_2002}, in which the energy density takes the form
\begin{align}
    \rho = \bar{\rho}(n) + \mu(n) \mathcal{S}(n_\mu), \label{eq:quasi_Hookean}
\end{align}
where an overbar indicates that a quantity is in an unsheared state and depends only on $n$, and the shear scalar is defined as \cite{Karlovini_2002}
\begin{align}
    \mathcal{S} =& \frac{1}{36} n^{-2}\left[(k^a{}_a)^3 - k^a{}_b k^b{}_c k^c{}_a -24~\text{Det}(k^a{}_b)\right] \nonumber\\
    =& \frac{1}{12}\left[\left(\frac{n_1}{n_2}-\frac{n_2}{n_1}\right)^2+\left(\frac{n_2}{n_3}-\frac{n_3}{n_2}\right)^2+\left(\frac{n_3}{n_1}-\frac{n_1}{n_3}\right)^2\right]. \label{eq:shear_scalar_general}
\end{align}
In the small deformation limit, it can be shown that $\mathcal{S} = s_{ab}s^{ab}$, and Eq.~\eqref{eq:quasi_Hookean} reduces to the Hookean equation of state.

Using thermodynamic relations, the stress energy tensor components can be determined by taking derivatives of Eq.~\eqref{eq:quasi_Hookean}. Namely, by expressing it in the form
\begin{align}
    T^{ab} = \rho u^a u^b + p^{ab},
\end{align}
the pressure tensor $p^{ab}$ is given by the generalized fundamental thermodynamic relation \cite{Carter_1972}:
\begin{align}
    p^{ab} =& -2 \frac{\partial \rho}{\partial h_{ab}} - \rho h^{ab} \nonumber\\
    =& \sum_\mu \left(n_\mu \frac{\partial\rho}{\partial n_\mu} - \rho\right) e_\mu{}^a e_\mu{}^b \nonumber\\
    =& \sum_\mu p_\mu e_\mu{}^a e_\mu{}^b, \label{eq:pressure_tensor}
\end{align}
where the eigenvalues $p_\mu$ give the pressures on the local surface normal to each principal deformation direction. The second line is obtained by applying the chain rule and using $dk_{ab} = 0$.

\section{Background model}
\label{sec:background_model}

The spacetime of the static spherically symmetric background is described by the following metric ansatz:
\begin{align}
    g_{ab} dx^a dx^b = -e^{\nu(r)} dt^2 + e^{\lambda(r)} dr^2 + r^2 d\theta^2+ r^2 \sin^2\theta d\phi^2. \label{eq:background_metric}
\end{align}

Unlike many previous works \cite{Carter_1975, Finn_1990, Penner_2011, Kruger_2015, Lau_2017, Gittins_2020, Andersson_2021, Gao:2025aqo} on elastic stellar perturbations, we allow the elastic layers to be sheared at the background level following Ref.~\cite{Karlovini_2002, Karlovini_2007}. As a result, the stress-energy tensor is in general anisotropic due to elasticity, and takes the form
\begin{align}
    T^{ab} = \rho u^a u^b + p_r e_r{}^a e_r{}^b  + p_\perp (e_\theta{}^a e_\theta{}^b + e_\phi{}^a e_\phi{}^b). \label{eq:background_stress}
\end{align}
Here, $p_r$ is the radial pressure and $p_\perp = p_\theta = p_\phi$ is the tangential pressure as defined in Eq.~\eqref{eq:pressure_tensor}. The equality between $p_\theta$ and $p_\phi$ follows from spherical symmetry.  The four-velocity and the spatial eigen-basis of $k_{ab}$ adapted to the principal deformation axis are given by
\begin{align}
    \mathbf{u} = \sqrt{-g^{tt}}\partial_t,  \hspace{1.5cm} 
    \mathbf{e}_\mu = \sqrt{g^{\mu \mu}} \partial_\mu,
\end{align}
where $\mu$ runs over $r, \theta, \phi$. The linear number densities, i.e., the square root of the eigenvalues of $k_{ab}$, are $n_r$, $n_\theta = n_\phi = n_\perp$, respectively.

A shear parameter, $z = n_r/n_\perp$, is introduced to describe the shear deformation. For a static spherically symmetric configuration, $z$ satisfies \cite{Karlovini_2002}
\begin{align}
    \frac{1}{z}\frac{dz}{dr} = \frac{1}{n}\frac{dn}{dr} - \frac{3}{r}\left[e^{(\lambda-\tilde\lambda)/2}z - 1\right], \label{eq:eom_z}
\end{align}
where $z(r=0) = 1$, and $e^{\tilde\lambda}$ governs the geometry of the relaxed reference state (i.e., $k_{ab}$). If $e^{\tilde\lambda} = 1$, the state represents a uniform and isotropic configuration in material space\footnote{The material space, in which the points are marked by each particle, provides a natural way to describe deformations within a continuous medium. Indeed, $e^{\tilde\lambda}$ is introduced as the $(\tilde r \tilde r)$ component of the relaxed state metric, where ($\tilde r, \tilde \theta, \tilde \phi$) are the spherical coordinates in material space (see \cite{Karlovini_2002} for the details). Since an additional mapping is required to relate the material space quantities to those in the full spacetime manifold [e.g., $k_{ab}$ in Eq.~\eqref{eq:Lagrangian_strain}], and the mapping is isomorphic, we deliberately avoid introducing the material space for simplicity, and only focus on the spacetime quantities that enter the Einstein field equations. A proper introduction of the material space can be found in, e.g., \cite{Karlovini_2002, Andersson_2021}}. Meanwhile, the unsheared state would match the particle's spatial configuration of the background star, and thus give $z \equiv 1$, if $e^{\tilde\lambda}$ satisfies
\begin{align}
    e^{\tilde\lambda} = \frac{e^{\lambda}}{z^2}\left(1+\frac{r}{3n}\frac{dn}{dr}\right)^{-2}. \label{eq:unsheared_limit}
\end{align}
We see that the two limits coincide ($e^{\tilde\lambda} = 1$ in Eq.~\eqref{eq:unsheared_limit}) for incompressible stars ($n = n_0$) in Newtonian limit ($e^{\lambda} = 1$).

We shall allow $e^{\tilde\lambda}$ to vary between the uniform-isotropic limit and the unsheared limit by introducing the interpolation function
\begin{align}
    e^{(\lambda-\tilde\lambda)/2}z - 1 = \left(e^{\lambda/2}z-1\right)(1-\zeta) + \left(\frac{r}{3n}\frac{dn}{dr}\right)\zeta, \label{eq:shear_interpolation}
\end{align}
with the dimensionless parameter $\zeta$ varying between $[0,1]$. The uniform-isotropic (unsheared) limit thus corresponds to $\zeta = 0$ ($\zeta=1$).

Using Eqs.~\eqref{eq:background_metric} and \eqref{eq:background_stress}, the Einstein equation gives the standard structural equations for a spherically symmetric anisotropic star:
\begin{align}
    \frac{dm}{dr} =& 4\pi r^2 \rho, \label{eq:TOV_m}\\
    \frac{d\nu}{dr} =& \frac{2m+8\pi r^3 p_r}{r^2 (1-2 m/r)} , \label{eq:TOV_nu}\\
    \frac{dp_r}{dr} =& -\frac{(\rho+p_r)(m+4\pi r^3 p_r)}{r^2 (1-2 m/r)} + \frac{2(p_\perp-p_r)}{r}, \label{eq:TOV_pr}
\end{align}
where $m = r(1-e^{-\lambda})/2$. We emphasize that although these structural equations are essentially the same, many previous works on anisotropic stars rely on effective relations between $\rho$, $p_r$, and $p_\perp$, which is a hybrid of an equation of state and some radial functions that force $p_\perp - p_r \sim \mathcal{O}(r^2)$ to avoid a divergence (e.g., \cite{Bowers_1974, Bayin_1982, Biswas_2019}). These models usually contain no information about the non-spherical configurations. On the other hand, the three-parameter quasi-Hookean equation of state Eq.~\eqref{eq:quasi_Hookean}, together with Eq.~\eqref{eq:eom_z}, provides a self-consistent description of matter that gives rise to anisotropy.

With spherical symmetry, the shear scalar [Eq.~\eqref{eq:shear_scalar_general}] becomes
\begin{align}
    \mathcal{S} = \frac{1}{6}\left(z^{-1}-z\right)^2.
\end{align}

The background structure is governed by Eqs.~\eqref{eq:TOV_m}-\eqref{eq:TOV_pr}, and Eq.~\eqref{eq:eom_z}. Since the dependent variables are $\{p_r, m, \nu, z\}$, we must rewrite Eq.~\eqref{eq:eom_z} in terms of the radial pressure $p_r$ and the shear parameter $z$ using the thermodynamic relation,
\begin{align}
    \frac{1}{n}\frac{dn}{dr} = \frac{1}{\bar{\beta}}\frac{d\bar{p}}{dr}= \frac{1}{\beta_{r,r}}\left\{\frac{dp_r}{dr} + \frac{3z}{r}\frac{\partial p_r}{\partial z} \left[e^{(\lambda-\tilde\lambda)/2}z - 1\right]\right\}, \label{eq:dndr}
\end{align}
where $\bar\beta$ is the bulk modulus, given by
\begin{align}
    \bar\beta = n \frac{d\bar p}{dn} = (\bar\rho + \bar p)\frac{d\bar p}{d \bar \rho}.
\end{align}
The compressional modulus $\beta_{r,r}$ follows the definition in Eq.~\eqref{eq:perturb_p}, where the comma merely separates the two indices rather than denoting a partial derivative. Using Eqs.~\eqref{eq:eom_z}, \eqref{eq:shear_interpolation}, and \eqref{eq:dndr}, we obtain
\begin{align}
    \frac{dz}{dr} =& \frac{z}{\beta_{r,r}}\frac{dp_r}{dr} + \frac{3z}{r\beta_{r,r}}\left(z\frac{\partial p_r}{\partial z}- \beta_{r,r} \right)\left[e^{(\lambda-\tilde\lambda)/2}z - 1\right], \label{eq:TOV_z_final}
\end{align}
with
\begin{align}
    e^{(\lambda-\tilde\lambda)/2}z - 1 =& \left[1 - \zeta\frac{z}{\beta_{r,r}}\frac{\partial p_r}{\partial z}\right]^{-1} \nonumber\\*
    &\times\left[\left(e^{\lambda/2}z-1\right)(1-\zeta) + \zeta\frac{r}{3\beta_{r,r}}\frac{dp_r}{dr}\right]. \label{eq:shear_interpolation_final}
\end{align}
The thermodynamic quantities are obtained by applying the quasi-Hookean equation of state [Eq.~\eqref{eq:quasi_Hookean}], the pressure tensor relations [Eq.~\eqref{eq:pressure_tensor}], and their derivatives:
\begin{align}
    \bar\rho =& \bar\rho(\bar{p}), \\
    \bar{p} =& p_r - (\Omega - 1)\mu \mathcal S + 2 \mu \chi, \\
    p_\perp =& p_r + 3 \mu \chi, \\
    \chi =& -\frac{z}{2} \frac{d\mathcal{S}}{dz} = \frac{1}{6}\left(z^{-2} - z^2\right), \\
    z\frac{\partial p_r}{\partial z} =& \frac{4}{3}\mu + 4\mu \mathcal{S} + 2(1-\Omega)\mu\chi, \\
    \beta_{r,r} =& n_r \frac{\partial p_r}{\partial n_r} =\bar\beta + \frac{4}{3}\mu + \bigg\{4\mu \mathcal S - 4\left(\Omega-\frac{1}{2}\right)\mu\chi \nonumber\\
    &+\mu \mathcal S \left[\Omega(\Omega-1)+\bar\beta \frac{d\Omega}{d\bar p}\right]\bigg\},\\
    \Omega =& \frac{\bar\beta}{\mu}\frac{d\mu}{d\bar p}.
\end{align}
Here, we simply summarize the final set of structural equations adapted to the quasi-Hookean equation of state (see Ref.~\cite{Karlovini_2002} for the explicit derivation).

In summary, Eqs.~\eqref{eq:TOV_m}--\eqref{eq:TOV_pr}, \eqref{eq:TOV_z_final} and \eqref{eq:shear_interpolation_final} form the set of structural equations of the elastic star, assuming the elastic matter admits the interpolated unsheared state [Eq.~\eqref{eq:shear_interpolation}]. 
At the stellar center, the variables satisfy $m(0) = \mathcal{O}(r^3)$, $\nu(0) = \nu_0 + \mathcal{O}(r^2)$, $p_r(0) = \bar{p}(0) + \mathcal{O}(r^2)$, $z(0) = 1 + \mathcal{O}(r^2)$.
The stellar radius, $R$, is determined from the condition $p_r(R) = 0$, and the constant $\nu_0$ is fixed by $\nu(R) = \ln{(1-2m(R)/R)}$. Note that this set of equations is consistent with Eqs. (172), (187)-(189) of Ref.~\cite{Karlovini_2002}\footnote{We have replaced $\bar{p}$ with $p_r$ as the dependent variable and reparametrized $e^{\tilde\lambda}$ with Eq.~\eqref{eq:shear_interpolation}.}, after fixing their sign error mentioned in Ref.~\cite{Karlovini_2005}.

\section{Perturbation framework}
\label{sec:perturbation}

We now consider linear polar perturbations of the static spherically symmetric elastic background configurations constructed in the preceding sections. The metric and matter perturbations are governed by the perturbed Einstein equations and perturbed matter equations of motion:
\begin{equation}
    \delta G_{ab} = 8\pi\delta T_{ab},\quad\delta(\nabla_a T^{ab}) = 0,
\end{equation}
where $\delta$ denotes an Eulerian perturbation. Eulerian and Lagrangian perturbations are related by $\Delta = \delta + \mathcal L_\xi$, where $\mathcal L_\xi$ denotes the Lie derivative along a displacement vector $\xi^a$ \cite{Friedman_1975}. The explicit expressions of $\delta T_{ab}$ are derived in Appendix~\ref{app:perturbed_Tab} (also see ~\cite{Karlovini_2007}). For a polar harmonic with indices $(\ell,m)$ and time dependence $e^{i\omega t}$, we write the metric perturbation in the Regge--Wheeler gauge~\cite{Regge:1957td} as
\begin{equation}
\begin{split}
    \delta g_{ab}dx^a dx^b &= -r^\ell Y_{\ell m}e^{i\omega t}\Big[ e^\nu H_0dt^2 + 2i\omega rH_1dtdr \\
     &\qquad+ e^\lam H_2dr^2 + r^2K\qty(d\theta^2 + \sin^2\theta\,d\phi^2)\Big],
\end{split}
\end{equation}
where $H_0(r)$, $H_1(r)$, $H_2(r)$, and $K(r)$ are functions of $r$ and $Y_{\ell m}(\theta,\phi)$ are spherical harmonics. The Lagrangian displacement is decomposed into radial and tangential parts as
\begin{equation}
\label{eq:displacement_ansatz}
    \xi^a\partial_a = r^{\ell - 1}e^{i\omega t}\qty[e^{-\lam/2}Y_{\ell m}W\partial_r - \frac{1}{r}D^AY_{\ell m}V\partial_A],
\end{equation}
where $D_A$ is the covariant derivative on the two-sphere. $W(r)$ and $V(r)$ are therefore the radial and tangential displacement amplitudes, respectively.

In order to express the perturbations as a first-order radial system, we introduce the Eulerian bulk-pressure variable $X(r)$ and the radial and tangential traction variables $T_1(r)$ and $T_2(r)$. The Eulerian perturbation of the unsheared pressure is defined by
\begin{equation}
    \delta\bar p = -r^\ell Y_{\ell m}e^{i\omega t}X ,
\end{equation}
while the total radial pressure perturbation is
\begin{equation}
    \delta p_r = -r^\ell Y_{\ell m}e^{i\omega t}\qty(X + \frac{T_1}{r^2}).
\end{equation}
$T_1$ therefore measures the elastic contribution to the radial traction. The tangential traction $T_2$ is defined through the radial-angular component of the perturbed stress-energy tensor:
\begin{equation}
    \delta\tensor{T}{^r_A} = r^{\ell-1}D_AY_{\ell m}e^{i\omega t}e^{-\lam}T_2.
\end{equation}
We emphasize that $X$ is an \emph{Eulerian} bulk-pressure variable, unlike the Lagrangian pressure variable commonly used in previous formalisms for perfect fluids \cite{Detweiler:1985zz} and solids with an unsheared background \cite{Kruger_2015}. With this choice, the equation for $T_2$ [Eq.~\eqref{eq:T2p}] contains no terms depending on the radial displacement $W$.

The perturbations can then be evolved using the six-dimensional state vector
\begin{equation}
    \mb y = (H_1,K,H_0,W,V,T_2)^\intercal,
    \label{eq:state_vector}
\end{equation}
and the remaining variables $H_2$, $X$, and $T_1$ can be determined algebraically at each radius. The six first-order perturbation equations are
\begin{widetext}
\begin{align}
    \frac{dH_1}{dr} &= \qty[\frac{1}{2}(\lam'-\nu') - \frac{\ell + 1}{r}]H_1 + \frac{e^\lam}{r}\qty[H_2 + K - 16\pi(\rho + p_\perp)V],\label{eq:H1p} \\
    \frac{dK}{dr} &= \frac{1}{r}H_2 + \frac{n_\ell + 1}{r}H_1 + \qty(\frac{1}{2}\nu' - \frac{\ell + 1}{r})K - \frac{8\pi(\rho + p_r)e^{\lam/2}}{r}W, \\
    \frac{dH_0}{dr} &= \frac{dK}{dr} - r\omega^2e^{-\nu}H_1 - \qty(\frac{1}{2}\nu' + \frac{\ell-1}{r})H_0 - \qty(\frac{1}{2}\nu' + \frac{1}{r})H_2 + \frac{\ell}{r}K - \frac{16\pi}{r}T_2,\label{eq:Kp} \\
    \frac{dW}{dr} &= -\qty[\frac{z'}{z} + \frac{3e^{(\lam - \tilde\lam)/2}z}{r} + \frac{\ell - 2}{r}]W + re^{\lam/2}\qty[\frac{1}{\bb}X - \frac{\ell(\ell + 1)}{r^2}V + \frac{1}{2}H_2 + K],\label{eq:Wp} \\
    \frac{dV}{dr} &= \frac{2z^2}{\mu r(2 + 3\mathcal{S} - 3\chi)}T_2 + \frac{e^{\lam/2}z^2}{r}W + \frac{2-\ell}{r}V,\label{eq:Vp} \\
    \begin{split}
        \frac{dT_2}{dr} &= -\frac{1}{2}re^\lam\qty[(\rho + p_\perp)H_0 + (p_r - p_\perp)H_2] - \frac{re^\lam}{2+6\mathcal{S}-3\chi(\Omega-1)}\bigg\{ \frac{1 + 3\mathcal{S} + 3\chi(\Omega - 1)}{r^2}T_1 \\
        &\qquad\qquad -\frac{1}{\bb}\qty[3\mu\Omega(\Omega-1)(\mathcal{S} + 3\mathcal{S}^2 - 3\chi^2) + \bb\qty(2 - 3\chi(\Omega-1) + 9\mu \mathcal{S}^2\dv{\Omega}{\bar p} + 3\mathcal{S}\qty(2 + \mu\dv{\Omega}{\bar p}))]X\bigg\} \\
        &\qquad + \qty[\frac{1}{2}(\lam' - \nu') - \frac{\ell + 1}{r}]T_2 + \frac{e^\lam}{r}\qty[2n_\ell\mu(1+\mathcal{S}) - r^2\omega^2e^{-\nu}(\rho + p_\perp)]V.
    \end{split}\label{eq:T2p}
\end{align}
The differential equations are accompanied by three algebraic relations
\begin{gather}
    H_2 = H_0 + 32\pi\mu(1+\mathcal{S})V,\label{eq:alg1} \\
    \begin{split}
        (2m + Q + n_\ell r)H_0 &= 8\pi r^3X + 8\pi Qe^{\lam/2}(\rho + p_r)W - \qty[(n_\ell + 1)Q - r^3\omega^2e^{-(\lam+\nu)}]H_1 \\
        &\qquad + \qty[n_\ell r - r^3\omega^2e^{-\nu} - \frac{e^\lam}{r}Q(2m+Q-r)]K + 8\pi r T_1 - 16\pi re^{-\lam}T_2,
    \end{split}\label{eq:alg2} \\
    \begin{multlined}
        \frac{1}{12}\mu r^2\qty[4 - 6\chi(2\Omega-1) + 3\mathcal{S}\qty(4 + \Omega(\Omega-1) + \bb\dv{\Omega}{\bar p})]X - \frac{\bb}{4}T_1 \\ \qquad\qquad= \frac{1}{4}\mu\bb\qty[2+6\mathcal{S}-3\chi(\Omega-1)]\qty[2ze^{-\tilde\lam/2}W - r^2 K + \ell(\ell + 1)V].
    \end{multlined}\label{eq:alg3}
\end{gather}
\end{widetext}
To simplify the perturbation equations and facilitate comparisons with the formulation of Ref.~\cite{Kruger_2015}, we have introduced above the following:
\begin{equation}
\label{eq:n_ell-Q}
    n_\ell\equiv \frac{1}{2}(\ell - 1)(\ell + 2),\quad Q\equiv\frac{1}{2}r^2e^{-\lam}\nu' = m + 4\pi r^3p_r.
\end{equation}
The equations for $H_1$, $K$, and $H_0$ follow from the $(t,\theta)$, $(t,r)$, and $(r,\theta)$ components of the perturbed Einstein equations, respectively; the equations for $W$ and $V$ follow from the definitions of $X$ and $T_2$, respectively; and the equation for $T_2$ follows from the $\theta$ component of the perturbed matter equation of motion. The algebraic relations in Eqs.~\eqref{eq:alg1} and \eqref{eq:alg2} follow from the $(\theta,\phi)$ and $(r,r)$ components of the perturbed Einstein equation, respectively, and Eq.~\eqref{eq:alg3} follows from the definition of $T_1$.
For numerical evolution, $H_2$ is first determined by Eq.~\eqref{eq:alg1}, after which Eqs.~\eqref{eq:alg2} and \eqref{eq:alg3} give a two-dimensional algebraic system for $X$ and $T_1$. 

Our formulation generalizes the elastic-crust equations of Kr\"uger \textit{et al.}~\cite{Kruger_2015} by allowing the background configuration to carry elastic shear. In the unsheared-background limit, the reference geometry $e^{\tilde\lam}$ satisfies Eq.~\eqref{eq:unsheared_limit}, leading to
\begin{equation}
    z=1,\quad z' = 0,\quad \mathcal S = \chi = 0,\quad p_\perp = p_r.
\end{equation}
In this limit, the nine perturbation equations in Eqs.~\eqref{eq:H1p}--\eqref{eq:alg3} reduce to those of Kr\"uger \textit{et al.} (labelled with subscript ``K'') under
\begin{equation}
\begin{gathered}
    \check\mu_{\rm K} = \frac{\mu}{2},\quad (\gamma p)_{\rm K} = \bb,\quad T_{1,\mathrm K} = T_1,\quad T_{2,\mathrm K} = T_2,\\ e^{-\nu/2}X_{\rm K} = X - \frac{e^{-\lam/2}p_r'}{r}W.
\end{gathered}
\end{equation}
The last relation reflects the fact that our $X$ is Eulerian, while Kr\"uger's $X_{\rm K}$ is proportional to the Lagrangian bulk-pressure perturbation, and the first relation reflects an erroneous factor of two in Kr\"uger's physical shear modulus~\cite{Lau_2018, Gittins_2020}.

We require regularity at the stellar center and impose vanishing total traction on the displaced stellar surface. Appendix~\ref{app:boundary_conditions} gives these conditions and the matching to the exterior Zerilli solution.

\section{Stellar model and numerical implementation}
\label{sec:stellar_model}

In this section, we apply our developed formalism to crystalline quark stars and discuss the numerical procedure used to determine their oscillation spectra. We first briefly discuss the modified MIT bag model quark-matter equation of state and shear modulus we use to construct the stellar model. Then, we summarize the numerical implementation, including the integration of the background and perturbation equations as well as mode identification and tracking through finding minima of the incoming-wave amplitude. This sets up the framework for the numerical results presented in the next section.

\subsection{Equation of state}
\label{subsec:eos}

We consider stars composed entirely of crystalline quark matter. As discussed in Secs.~\ref{sec:elastic_theory} and~\ref{sec:background_model}, the background and perturbation equations require the unsheared density $\bar\rho(\bar p)$, the bulk modulus $\bar\beta(\bar p)$, and the shear modulus $\mu(\bar p)$. For the bulk equation of state, we use the modified MIT bag model of Alford \text{et al.}~\cite{Alford:2004pf}, whose thermodynamic potential (in natural units $\hbar=c=1$) is
\begin{equation}
    \Omega_{\rm QM} = -\frac{3a_4}{4\pi^2}\mu_q^4 + \frac{3a_2}{4\pi^2}\mu_q^2 + B_{\rm eff}.
\end{equation}
Here, $\mu_q$ is the quark chemical potential, $a_4$ parameterizes QCD corrections to the free-quark contribution, $a_2$ represents quark-mass and pairing effects, and $B_{\rm eff}$ is an effective bag constant. Defining $x\equiv\mu_q^2$, the pressure and energy density are
\begin{align}
    \bar p &= -\Omega_{\rm QM} = \frac{3}{4\pi^2}(a_4x^2 - a_2x) - B_{\rm eff}, \\
    \bar\rho &= \Omega_{\rm QM} - \mu_q\pdv{\Omega_{\rm QM}}{\mu_q} = \frac{3}{4\pi^2}(3a_4x^2 - a_2x) + B_{\rm eff}.
\end{align}
The physical branch
\begin{equation}
    x(\bar p) = \frac{a_2 + \sqrt{a_2^2 + \frac{16\pi^2}{3}a_4(\bar p + B_{\rm eff})}}{2a_4}
\end{equation}
provides $\bar\rho(\bar p)$ and the bulk modulus
\begin{equation}
    \bar\beta = (\bar\rho + \bar p)\frac{d\bar p}{d\bar\rho} = \frac{3x(2a_4x - a_2)^2}{2\pi^2(6a_4x - a_2)}.
\end{equation}

For the shear modulus, we adopt the scale calculated by Mannarelli \textit{et al.}~\cite{Mannarelli:2007bs} for the CubeX and 2Cube45z crystalline color superconducting (CCS) phases:
\begin{equation}
    \mu = (\unit[2.47]{MeV/fm^3})\qty(\frac{\Delta}{\unit[10]{MeV}})^2\qty(\frac{\mu_q}{\unit[400]{MeV}})^2,
\end{equation}
where $\Delta$ is the crystalline pairing gap, taken to be constant within each star. We adopt this magnitude as an effective isotropic shear modulus in the quasi-Hookean model. The shear modulus of the CCS phase can be up to three orders of magnitude larger than that of conventional neutron-star crusts~\cite{Strohmayer_1991}, making this phase useful for studying the effects of background shear on stellar oscillations. We treat $a_2$ and $\Delta$ as independent phenomenological parameters, so varying $\Delta$ changes the shear modulus while keeping the unsheared equation of state fixed. We note that the same bulk equation of state and rigidity scale have been used in other relativistic studies of solid quark stars~\cite{Mannarelli_2014, Mannarelli_2015, Lau_2017}. A comparable shear modulus has also been proposed for a rigid quark matter phase distinct from the CCS phase~\cite{Xu_2003, Zhou_2004, Lai_2023, Shen_2026}.

Since $\mu\propto x$, the constitutive functions reduce to
\begin{align}
    \Omega &= \frac{\bar\beta}{\mu}\frac{d\mu}{d\bar p} = \frac{2(2a_4x-a_2)}{6a_4x - a_2}, \\
    \frac{d\Omega}{d\bar p} &= \frac{32\pi^2a_4a_2}{3(2a_4x-a_2)(6a_4x-a_2)^2}.
\end{align}
These functions and their derivatives are evaluated directly from these expressions, avoiding numerical differentiation of the equation of state. 

Additionally, we comment on the control case $a_2=0$. Here, we have
\begin{equation}
    \bar\rho = 3\bar p + 4B_{\rm eff},\quad\bar\beta = \frac{4}{3}(\bar p + B_{\rm eff}),\quad \Omega = \frac{2}{3},
\end{equation}
so the bulk equation of state is independent of $a_4$. Meanwhile,
\begin{equation}
    \mu\propto\Delta^2\qty[\frac{4\pi^2(\bar p + B_{\rm eff})}{3a_4}]^{1/2}\propto\Delta^2a_4^{-1/2}
\end{equation}
at some $\bar p$ and $B_{\rm eff}$. Therefore, the unsheared equilibrium configuration is independent of $a_4$, while a sheared background and the oscillation spectrum can retain an $a_4$ dependence through $\mu$. Setting $\Delta\propto a_4^{1/4}$ keeps both the equation of state and shear modulus unchanged under variation of $a_4$ at a given $B_{\rm eff}$.

\begin{table}[btp]
    \centering
    \caption{Baseline model parameters used for the numerical simulations and mode calculations. The choice $\zeta = 0$ corresponds to a flat reference material space metric and a sheared background. \label{tab:baseline_params}}
    \begin{ruledtabular}
    \begin{tabular}{lc}
        Parameter & Baseline \\
        \hline
        $a_4$ & 1 \\
        $\sqrt{a_2}$ (MeV) & 100 \\
        $B_{\rm eff}^{1/4}$ (MeV) & 145 \\
        $\Delta$ (MeV) & 15 \\
        $\rho_c/(\unit[10^{14}]{g/cm^3})$ & 9.88 \\
        $\zeta$ & 0
    \end{tabular}
    \end{ruledtabular}
\end{table}

In Table~\ref{tab:baseline_params}, we list the baseline parameters used in Sec.~\ref{sec:results}. The central density is defined by $\rho_c \equiv\rho(0) = \bar\rho(0)$, where the second equality follows from regularity and the vanishing of the central shear. In general, we vary one parameter while the others are fixed at their baseline values.

\subsection{Numerical implementation and mode identification}
\label{subsec:numerical}

For each set of model parameters, we construct the equilibrium configuration as described in Sec.~\ref{sec:background_model}. We start the integration at $r_{\rm min} = \unit[100]{cm}$ using the regular expansions at the stellar center in Appendix~\ref{app:boundary_conditions}. 

We now explain the numerical implementation for solving the perturbation equations. All of our numerical mode calculations focus on $\ell = 2$. For each real trial frequency, the three independent regular perturbation solutions defined in Appendix~\ref{subsec:regularity} are integrated from $r_{\min}$ to the stellar surface. The elastic perturbation equations [Eqs.~\eqref{eq:H1p}--\eqref{eq:T2p}] are numerically stiff, so during outward integration, one solution can grow rapidly and dominate the others, making the numerical basis nearly linearly dependent. To account for this, we periodically reorthogonalize the basis using a QR decomposition method (see Appendix~\ref{app:QR} for details).

The real frequencies of long-lived modes are estimated from the minima of $\log_{10}|A_{\rm in}|$ (where $A_\mathrm{in}$ is the amplitude of the ingoing wave for the Zerilli function at infinity, see Appendix~\ref{subsec:surface}) along the real-frequency axis, following Kr\"uger \textit{et al.}~\cite{Kruger_2015}. We first scan the spectrum to locate candidate resonances, then refine their frequencies using a denser frequency scan in a small interval around it. Distinct closely spaced minima are retained as separate candidates so that both modes can be tracked during parameter continuation.

As a model parameter is varied, we perform both independent spectrum scans and local searches around previously identified frequencies. Candidates are matched to the preceding model using both frequency proximity and the overlap of their reconstructed eigenfunctions. Specifically, the radial and tangential displacements are compared at common $x = r/R$. For two modes $i$ and $j$, we define their inner product as
\begin{equation}
    \ev{i,j} = \int_0^1x^4\qty[e^{-(\lambda_i + \lambda_j)/2} W_i^*W_j + 6V_i^*V_j]\,dx,
\end{equation}
where $\lambda_i(x)$ is the background metric function evaluated at $r=xR_i$ in the stellar model for mode $i$ and the factor of 6 is the angular weight $\ell(\ell+1)$ of the tangential displacement. The normalized overlap
\begin{equation}
    \mathcal O_{ij} = \frac{\qty|\ev{i,j}|}{\sqrt{\ev{i,i}\ev{j,j}}}
\end{equation}
is then independent of the overall amplitude and phase of either eigenfunction. This comparison allows us to follow the displacement pattern through stars with different radii while preserving the relative radial and tangential motion.

When neighboring candidates give an uncertain assignment, we introduce finer parameter sampling and additional local frequency searches. Displacement information is particularly important when pressure and shear modes approach one another, since using just frequency proximity can select a different branch. Parameter continuation follows each chosen baseline mode along a continuous branch, and its displacement eigenfunctions are used to assess changes in its behavior. This distinction allows the frequency shifts discussed below to be associated with specific mode branches even when their behavior evolves through mixing.

\begin{figure}[tbp]
    \centering
    \includegraphics[width=0.95\linewidth]{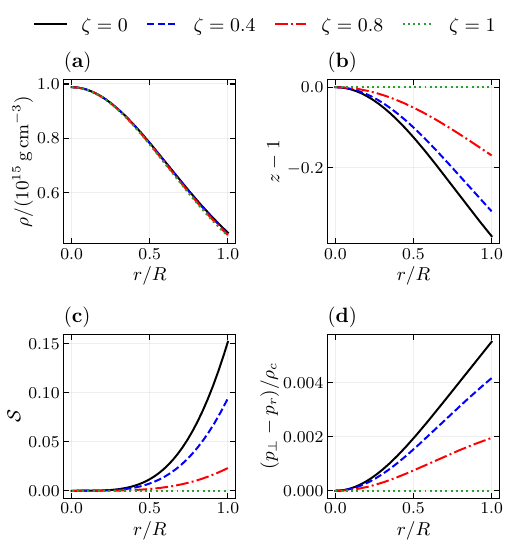}
    \caption{Equilibrium profiles of (a) total density, (b) $z-1$, (c) shear scalar $\mathcal S$, and (d) pressure anisotropy for selected values of the interpolation parameter $\zeta$. The central density is fixed, and each profile uses its own $r/R$. The outward increase in background shear produces $p_\perp>p_r$, and both background shear and anisotropy vanish in the unsheared limit $\zeta=1$.}
    \label{fig:background_profiles}
\end{figure}

\section{Results}
\label{sec:results}

In this section, we show how background shear changes both the equilibrium structure of an elastic star and its oscillation frequencies. We first examine how the resulting pressure anisotropy modifies the mass, radius, and density profile of the star. We then discuss the changes in the quasinormal mode spectrum. Varying the gap parameter and the parameters in the bulk equation of state allows us to compare changes in the stellar structure with changes in the elastic restoring forces. Throughout this section, we use $\ell=2$ and the baseline parameters of Table~\ref{tab:baseline_params}. Consistent with Sec.~\ref{sec:background_model}, $\zeta=0$ denotes the sheared star with flat material space metric, while $\zeta=1$ denotes the relaxed elastic star with zero background shear.

\subsection{Equilibrium response to background shear}

The pressure anisotropy produced by background shear modifies the hydrostatic equilibrium of the star. Figure~\ref{fig:background_profiles} shows the equilibrium profiles for several values of $\zeta$, with parameters and central density given by their baseline values. Regularity requires $z\to 1$ and $\mathcal S\to 0$ at the center, while background shear develops as we travel outwards, as shown by the $z-1$ and $\mathcal S$ profiles in Figs.~\ref{fig:background_profiles}(b) and~(c). From Fig.~\ref{fig:background_profiles}(d), we can see that the tangential pressure $p_\perp$ exceeds the radial pressure $p_r$, so the anisotropy term $2(p_\perp - p_r)/r$ in the generalized TOV equation opposes the gravitational term [see Eq.~\eqref{eq:TOV_pr}]. Background shear therefore modifies the equilibrium state both through changes in the radial pressure and pressure anisotropy, modifying the density profile. Increasing $\zeta$ reduces the background shear and pressure anisotropy, and the density profile in Fig.~\ref{fig:background_profiles}(a) approaches that of the unsheared background.

\begin{table}[b]
    \centering
    \caption{Sheared configurations at $\zeta=0$ and their percentage differences from the relaxed configuration. All gap parameters have the same relaxed background, $M=1.6308\,M_\odot$ and $R = \unit[10.8875]{km}$. \label{tab:response_data}}
    \begin{ruledtabular}
    \begin{tabular}{cccccc}
         $\Delta$ (MeV) & $M/M_\odot$ & $R$ (km) & $\delta M$ [\%] & $\delta R$ [\%] & $\delta(M/R^3)$ [\%] \\
        \hline
        10 & 1.6563 & 10.9171 & 1.565 & 0.272 & 0.740 \\
        15 & 1.6873 & 10.9512 & 3.461 & 0.585 & 1.667 \\
        20 & 1.7288 & 10.9935 & 6.008 & 0.974 & 2.970 \\
        25 & 1.7792 & 11.0396 & 9.098 & 1.397 & 4.650
    \end{tabular}
    \end{ruledtabular}
\end{table}

\begin{figure}[tb]
    \centering
    \includegraphics[width=0.95\linewidth]{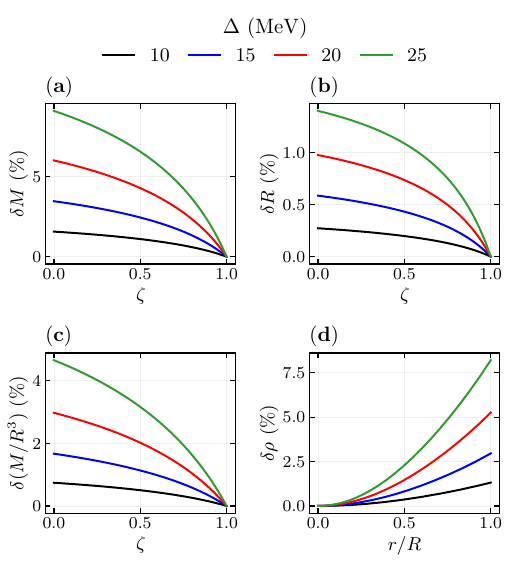}
    \caption{Percentage changes in (a) mass, (b) radius, and (c) $M/R^3$ relative to the unsheared $\zeta=1$ limit for various gap parameters, with baseline central density and bulk equation of state. (d) Density differences $\delta\rho(r/R) = \rho_{\zeta=0}(r/R)/\rho_{\zeta=1}(r/R) - 1$ between sheared and unsheared configurations. All gap parameters share the same unsheared background.}
    \label{fig:structural_response}
\end{figure}

The dependence on the gap parameter $\Delta$ shows how the shear modulus affects the equilibrium response to background shear. For the interpolation comparisons, we define
\begin{equation}
    \delta q(\zeta) \equiv \frac{q(\zeta)}{q(1)} - 1,
\end{equation}
where $q(1)$ is evaluated for the unsheared background with the same parameters and central density. Figure~\ref{fig:structural_response} shows that a larger gap produces larger differences in mass, radius, and density between the sheared and unsheared configurations, and Table~\ref{tab:response_data} lists the differences between the two endpoints $\zeta=0$ and $\zeta = 1$. 

For these configurations, background shear increases the mass by a larger amount than the radius [Figs.~\ref{fig:structural_response}(a) and~(b)]. At the baseline gap $\Delta = \unit[15]{MeV}$, the star in the uniform-isotropic limit $\zeta=0$ is about $3.5\%$ more massive than its unsheared counterpart, although the energy density stored in shear $\mu\mathcal S$ does not exceed $0.18\%$ of the total energy density. Indeed, the difference between these scales shows that the mass increase cannot be understood as simply adding shear energy to a fixed matter distribution, as discussed above. 

We compare the density profiles in Fig.~\ref{fig:background_profiles}(a) at equal $r/R$, with each configuration using its own radius. As shown in Fig.~\ref{fig:structural_response}(d), the density difference extends through the stellar interior and grows toward the surface. The outer layers therefore contribute significantly to the mass difference, since the mass integral weights the density by $r^2$. The relatively small differences between the density profiles in Fig.~\ref{fig:background_profiles}(a) therefore produce a substantial change in the integrated mass and consequently in $M/R^3$ [Fig.~\ref{fig:structural_response}(c)].

We note that larger changes in stellar structure do not require greater background shear. In fact, in the sheared configurations compared here, the surface value of $\mathcal S$ actually decreases slightly as the gap increases. However, at a given thermodynamic state, $\mu\propto\Delta^2$, so a smaller shear deformation can produce a larger pressure anisotropy $p_\perp - p_r = 3\mu\chi$. The resulting increase in pressure anisotropy explains why a larger gap produces a greater change in the density profile along the interpolation. At $\zeta=1$, the background shear and pressure anisotropy vanish, so $\mathcal S = \chi = 0$ and $p_r = p_\perp$. In our model, since the gap enters the shear modulus but not the bulk equation of state, the unsheared equilibrium profiles coincide for all gaps at the same central density. Nevertheless, the oscillations of the star remain sensitive to the gap because perturbations produce shear stresses even when the background is unsheared. The common background therefore allows us to examine how the shear modulus affects the oscillations while keeping the equilibrium structure fixed.

\begin{figure*}[htb!]
    \centering
    \includegraphics[width=0.95\linewidth]{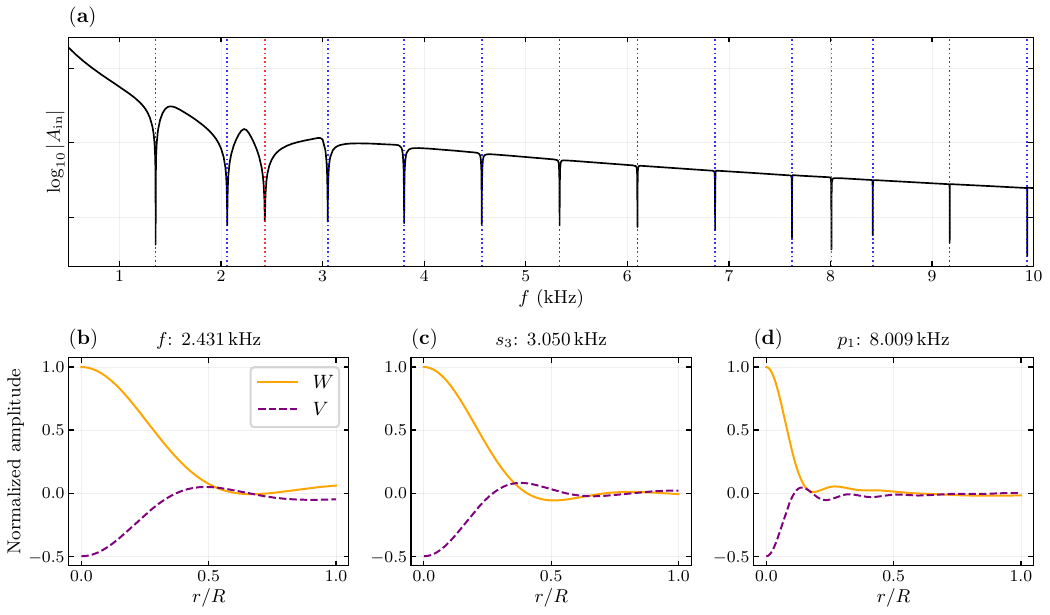}
    \caption{Oscillation spectrum and representative displacement amplitudes for the baseline model. (a) Incoming-wave amplitude $\log_{10}|A_{\rm in}|$ with the surface normalization of Appendix~\ref{app:QR}. Red dotted vertical lines mark the $f$ and $p_1$ modes, and blue dotted vertical lines mark the $s$ modes. (b)--(d) Radial amplitude $W$ (orange) and tangential amplitude $V$ (dashed purple) for the $f$-, $s_3$-, and $p_1$-modes, with shared phase and normalization. The radial factors of the perturbation ansatz in Eq.~\eqref{eq:displacement_ansatz} are not included.}
    \label{fig:baseline_spectrum}
\end{figure*}

\subsection{Quasinormal modes}

Now, we consider the real parts of the long-lived quasinormal mode frequencies, which we estimate from the minima of $|A_{\rm in}|$ as described in Subsec.~\ref{subsec:numerical}. Figure~\ref{fig:baseline_spectrum}(a) shows the spectrum for the baseline parameters at $\zeta=0$. We do not attempt to propose a robust mode classification scheme for elastic stars in this work. Instead, we analyze the modes in the baseline model, which lets us identify the fundamental ($f$-)modes and pressure ($p$-) modes from their frequencies and eigenfunctions, which are similar to their fluid-limit counterparts. The remaining modes are then identified as shear ($s$-)modes. These modes were first classified in Ref.~\cite{McDermott1988} in the context of a neutron star crust with an unsheared background configuration, whose composite waves are predominantly transverse to the propagation direction and are supported by shear stress. We then continuously track the modes as we vary the model parameters, so that each mode retains its label even if it exchanges properties with another mode during an avoided crossing. In this way, the mode labels always follow the same order in (real) frequency as that of the baseline model. 

\begin{table}[b]
    \centering
    \caption{Frequencies of quasinormal modes of the baseline model in the interval $0.5$--$10$~kHz. The modes are identified as fundamental ($f$), pressure ($p$), or shear ($s$), and these names are retained along their continuous parameter branches \label{tab:baseline_modes}}
    \begin{ruledtabular}
    \begin{tabular}{cc|cc}
        Mode & Frequency (kHz) & Mode & Frequency (kHz) \\
        \hline
        $s_1$ & 1.3558 & $s_7$ & 6.0990 \\
        $s_2$ & 2.0608 & $s_8$ & 6.8637 \\
        $f$ & 2.4308 & $s_9$ & 7.6202 \\
        $s_3$ & 3.0501 & $p_1$ & 8.0088 \\
        $s_4$ & 3.8022 & $s_{10}$ & 8.4161 \\
        $s_5$ & 4.5667 & $s_{11}$ & 9.1729 \\
        $s_6$ & 5.3329 & $s_{12}$ & 9.9368
    \end{tabular}
    \end{ruledtabular}
\end{table}

In Fig.~\ref{fig:baseline_spectrum}(a), the $f$- and $p_1$-mode are shown in red and the twelve shear modes $s_1$-$s_{12}$ in blue, the frequencies of which are listed in Table~\ref{tab:baseline_modes}. Two shear modes lie below the $f$-mode, while the higher shear modes form an approximately evenly spaced sequence. The presence of shear modes below the $f$-mode also shows that the $f$-mode cannot be identified simply as the lowest-frequency oscillation. The shear modes arise from nonzero shear modulus and remain present even when the background is unsheared. At the unsheared endpoint ($\zeta = 1$), our mode frequencies are consistent with those reported by Lau~\cite{Lau_2018} for the same solid quark star model. We note that we find the same number of modes in the sheared and unsheared configurations. Even though the background shear introduces anisotropic stress, leading to direction-dependent speeds of sound for both the longitudinal and transverse waves~\cite{Karlovini_2002, Dong:2024lte}, no new pressure or shear modes emerge from the new distinct sound waves in the sheared configuration.

The mode classifications specify their principal restoring mechanisms, but they do not imply independent radial or tangential motions. Indeed, pressure, gravity, and elastic stresses enter the same polar perturbation equations, so the $f$- and $p$-modes can respond to changes in the shear modulus, while $s$-modes can also have a radial displacement. The eigenfunctions in Figs.~\ref{fig:baseline_spectrum}(b)--(d) show the radial and tangential displacement amplitudes $W$ and $V$ for the $f$-, $s_3$-, and $p_1$-modes. The radial displacement $W$ has two internal nodes for the $f$-mode and one internal node for the $p_1$-mode. For the $s_3$-mode, both $W$ and $V$ have three internal nodes, occurring at different radii. Its nonzero radial displacement also shows that shear modes involve both radial and tangential motion, even though their characteristic restoring forces arise from shear stresses. We note that the radial factors in the perturbation ansatz [Eq.~\eqref{eq:displacement_ansatz}] must also be included to obtain the physical displacement. In particular, the finite central values of $W$ and $V$ are consistent with vanishing central displacement for $\ell = 2$.

In the neutron star models of Kr\"uger \textit{et al.}~\cite{Kruger_2015}, the $s$-mode displacement is predominantly transverse and concentrated in the elastic crust, while the $f$- and $p_1$-mode frequencies are weakly affected by the crust elasticity except near avoided crossings with shear modes. In this paper, the entire star is elastic, so shear can affect the oscillations throughout the stellar interior. Since background shear changes the density and pressure profiles, the $f$- and $p_1$-mode frequencies can be affected by both elastic stresses throughout the star and changes in the equilibrium structure.

\begin{figure}[b]
    \centering
    \includegraphics[width=0.95\linewidth]{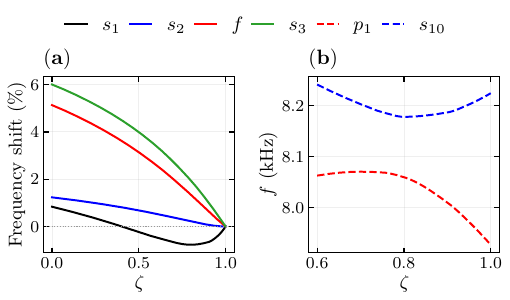}
    \caption{Mode response as background shear is reduced (i.e., $\zeta$ is increased) at baseline parameters. (a)~Percentage frequency shifts of the $f$-mode and the first three $s$-modes relative to each mode at $\zeta = 1$. (b)~Frequencies of the $p_1$- and $s_{10}$-modes near their closest approach.}
    \label{fig:mode_continuations}
\end{figure}

\begin{figure*}[htb!]
    \centering
    \includegraphics[width=0.95\linewidth]{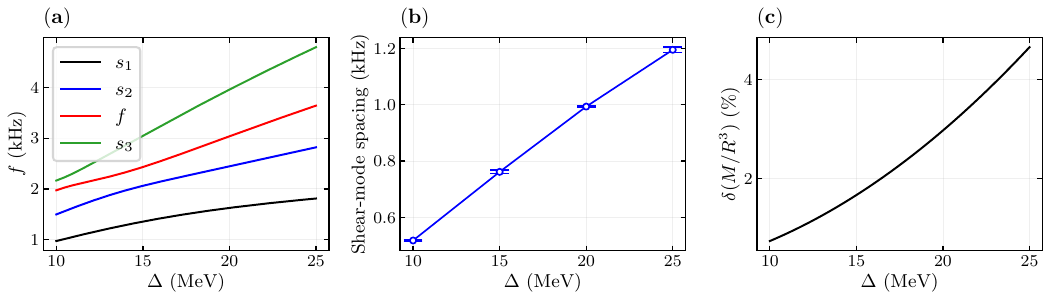}
    \caption{Effect of varying the pairing gap $\Delta$ at $\zeta = 0$. (a)~Frequencies of the $f$-mode and the first three $s$-modes. (b)~Mean spacing of successive higher $s$-modes at $\Delta=10$, 15, 20, and 25 MeV, where bars give the standard deviations among the spacings. (c)~Percentage increase in $M/R^3$ relative to the unsheared configuration at the same central density.}
    \label{fig:gap_dependence}
\end{figure*}

We keep the mode labels assigned at the baseline parameters as we follow each mode by matching displacements, which gives a continuous connection to the baseline mode. This matters when modes approach one another, where our label identifies the mode we have followed, even if its displacement no longer resembles the baseline mode's. We first follow the $f$-mode and the three lowest $s$-modes, the $f$-mode's neighbors.

Figure~\ref{fig:mode_continuations}(a) shows that all four frequencies are higher in the sheared star than in the unsheared star at the baseline gap $\Delta = \unit[15]{MeV}$. Specifically, relative to the unsheared star, the frequencies of the $s_1$-, $s_2$-, $f$-, and $s_3$-modes increase by $0.83\%$, $1.23\%$, $5.13\%$, and $6.00\%$, respectively, at $\zeta=0$. The higher $f$-mode frequency at $\zeta=0$ agrees in sign with the increase expected from the larger $M/R^3$ in Fig.~\ref{fig:structural_response}(c). As background shear is reduced, the $f$-mode frequency decreases towards its unsheared value, while the $s_1$-mode frequency falls below its unsheared value, reaching a fractional shift of $-0.78\%$ at $\zeta=0.8$ before rising again. Although all four modes experience the same change in equilibrium profiles, their frequencies have a more complicated dependence on their background shear, shifting in opposite directions, which may reflect differences in their eigenfunctions.

At higher frequencies, the $p_1$-mode approaches the $s_{10}$-mode, then moves away from it, as displayed in Fig.~\ref{fig:mode_continuations}(b). The two modes remain distinct, with the smallest sampled separation (about $\unit[119]{Hz}$) at $\zeta=0.75$, but their displacements give a strong indication of mode mixing. Indeed, using the overlap defined in Subsec.~\ref{subsec:numerical}, comparing both modes to the same baseline $p_1$-mode displacement, we find that the lower-frequency mode closely resembles the $p_1$-mode at $\zeta=0.6$, the two overlaps are almost equal near $\zeta=0.8$, and by $\zeta=1$, the upper-frequency mode has the larger overlap ($0.91$ compared with $0.39$ for the lower one). The close approach and transfer of the $p_1$-mode displacement pattern between the two continuous branches are consistent with an avoided crossing (see, e.g., \cite{Aizenman_1977}). We emphasize that the labels in Fig.~\ref{fig:mode_continuations}(b) follow the branches through this interaction, but they do not imply that the lower mode's displacement stays more pressure-like.

\subsection{Gap and background shear dependence}

We now examine changes in the pairing gap and changes in background shear. In Fig.~\ref{fig:gap_dependence}, we first vary $\Delta$ at fixed $\zeta = 0$, bulk equation of state, and central density. All four low-mode frequencies rise over the gap interval $\Delta = 10$ to $\unit[25]{MeV}$, as shown in Fig.~\ref{fig:gap_dependence}(a). However, they all do so at different rates, since increasing the shear modulus changes the elastic restoring forces as well as the equilibrium pressure anisotropy and density profile. Figure~\ref{fig:gap_dependence}(c) shows the resulting percentage increase in $M/R^3$ relative to the common unsheared configuration in Fig.~\ref{fig:structural_response}, whose equilibrium structure is independent of the pairing gap.

The effect of the shear modulus is especially clear in the higher $s$-modes. Their mean spacing more than doubles between $\Delta = 10$ and $\unit[25]{MeV}$ [Fig.~\ref{fig:gap_dependence}(b)], whereas the change in $M/R^3$ over the same interval is only a few percent [Fig.~\ref{fig:gap_dependence}(c)]. For successive standing shear waves, the characteristic frequency spacing is given by the shear wave travel time across the elastic region~\cite{Kruger_2015}. At a given thermodynamic state, the shear wave speed in unsheared matter scales as $\sqrt{\mu/(\bar\rho + \bar p)}$~\cite{Karlovini_2002}, and therefore as $\Delta$ for the shear modulus used here. This gives a physical reason for the approximately linear increase in spacing shown in Fig.~\ref{fig:gap_dependence}(b). This proportionality is approximate, since the shear wave speed varies with radius and propagation direction, and increasing $\Delta$ also changes the stellar structure and gravitational redshift of the observed frequencies. We would therefore not expect the same spacing law to describe the individual low modes in Fig.~\ref{fig:gap_dependence}(a). 

\begin{figure}[tb]
    \centering
    \includegraphics[width=0.95\linewidth]{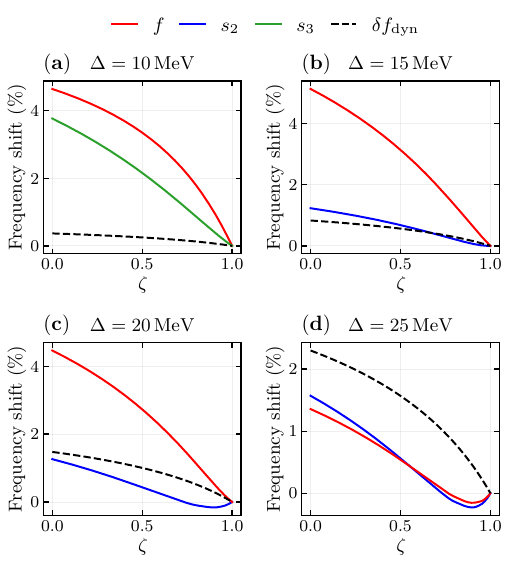}
    \caption{Frequency shifts along the interpolation at (a)~$\Delta = 10$, (b)~$15$, (c)~$20$, and (d)~$\unit[25]{MeV}$. In each, the $f$-mode is compared with a nearby $s$-mode, namely the $s_3$-mode at $\unit[10]{MeV}$ and the $s_2$-mode at the other gaps. Each mode is referenced to its own frequency at $\zeta = 1$ and the same gap. The dashed curve is the fractional change in $\sqrt{M/R^3}$ from Eq.~\eqref{eq:deltaf_dyn}.}
    \label{fig:frequency_density_comparison}
\end{figure}

We next hold the gap fixed and vary the background shear interpolation parameter $\zeta$. In this comparison, we examine how much of a mode's frequency shift could be anticipated from the change in mean density, since the characteristic frequency entering empirical $f$-mode relations scales as $\sqrt{M/R^3}$ for fluid stars~\cite{Andersson:1997rn}. In Fig.~\ref{fig:frequency_density_comparison}, we compare each mode's fractional shift from its unsheared frequency with the fractional change in this scale,
\begin{equation}
    \delta f_{\rm dyn}(\zeta) = \sqrt{\frac{[M/R^3](\zeta)}{[M/R^3](1)}} - 1,
    \label{eq:deltaf_dyn}
\end{equation}
which tests a common rescaling of the frequencies.

In Figs.~\ref{fig:frequency_density_comparison}(a) and (b), the fractional shift in the $f$-mode frequency already differs significantly in magnitude from that predicted by the mean density scaling. At the larger gaps in Figs.~\ref{fig:frequency_density_comparison}(c) and~(d), even the sign of some mode shifts can differ from $\delta f_{\rm dyn}$ over part of the interpolation. Background shear increases $M/R^3$ at both gaps, yet at $\Delta=\unit[20]{MeV}$ and $\zeta=0.9$, the $s_2$-mode actually shifts down while the $f$-mode shifts up. Surprisingly, at $\unit[25]{MeV}$, where the equilibrium structure changes are the largest, the fractional increase in the $f$-mode frequency is the smallest of the four gaps in Fig.~\ref{fig:frequency_density_comparison}. Even the sign of the $f$-mode shift at the endpoints doesn't describe the whole interpolation, e.g., at $\Delta = \unit[25]{MeV}$, its frequency falls below its unsheared value around $\zeta=0.9$ while $M/R^3$ stays above its unsheared value [Fig.~\ref{fig:frequency_density_comparison}(d)]. We can conclude that although a larger gap makes the equilibrium more sensitive to background shear, it doesn't necessarily produce a larger $f$-mode shift. Background shear changes both the stellar structure on which a mode propagates and the perturbed stresses associated with its displacement, and a single measure of the mean density can't capture both effects.

\subsection{Equation of state dependence}

\begin{figure}[tb]
    \centering
    \includegraphics[width=0.95\linewidth]{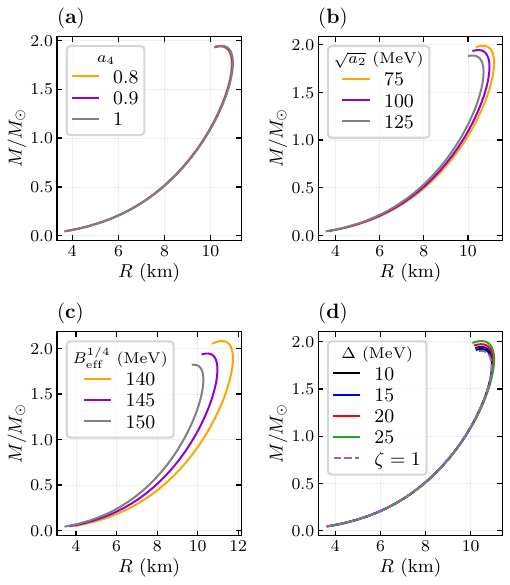}
    \caption{Mass-radius relations for different values of (a)~$a_4$, (b)~$\sqrt{a_2}$, (c)~$B_{\rm eff}^{1/4}$, and (d)~$\Delta$, with the remaining parameters fixed at their baseline values. All solid curves have $\zeta = 0$, and the dashed curve in (d) gives the unsheared sequence common for all gaps. Each curve is generated by increasing the central density through the maximum mass.}
    \label{fig:mass_radius_sequences}
\end{figure}

Finally, we examine how the parameters of the bulk equation of state affect the stellar structure and oscillation frequencies. Figure~\ref{fig:mass_radius_sequences} shows the mass-radius relations obtained by varying the central density while holding the model parameters fixed along each curve. Increasing $B_{\rm eff}^{1/4}$ raises the zero-pressure density of the unsheared quark matter and shifts the sequence toward smaller radii and lower maximum masses [Fig.~\ref{fig:mass_radius_sequences}(c)]. Increasing $a_2$ also raises the unsheared energy density at a given pressure and lowers the maximum mass [Fig.~\ref{fig:mass_radius_sequences}(b)]. The sequences are much less sensitive to $a_4$ over the range shown [Fig.~\ref{fig:mass_radius_sequences}(a)]. However, changing $a_4$ also changes the quark potential, and hence the shear modulus, at a given unsheared pressure, so the similar mass-radius curves can correspond to noticeably different oscillation frequencies.

The gap changes the mass-radius relations differently. Since $\Delta$ enters only through the shear modulus in our model, all gaps give the same unsheared sequence, shown as the dashed curve in Fig.~\ref{fig:mass_radius_sequences}(d). The sheared sequences are close together at low mass and only separate clearly near the maximum mass. Increasing the gap raises the maximum mass, but there is little change in the corresponding radius. This trend is consistent with the larger mass increase caused by background shear at higher $\Delta$ in Fig.~\ref{fig:structural_response}.

\begin{figure}[tb]
    \centering
    \includegraphics[width=0.95\linewidth]{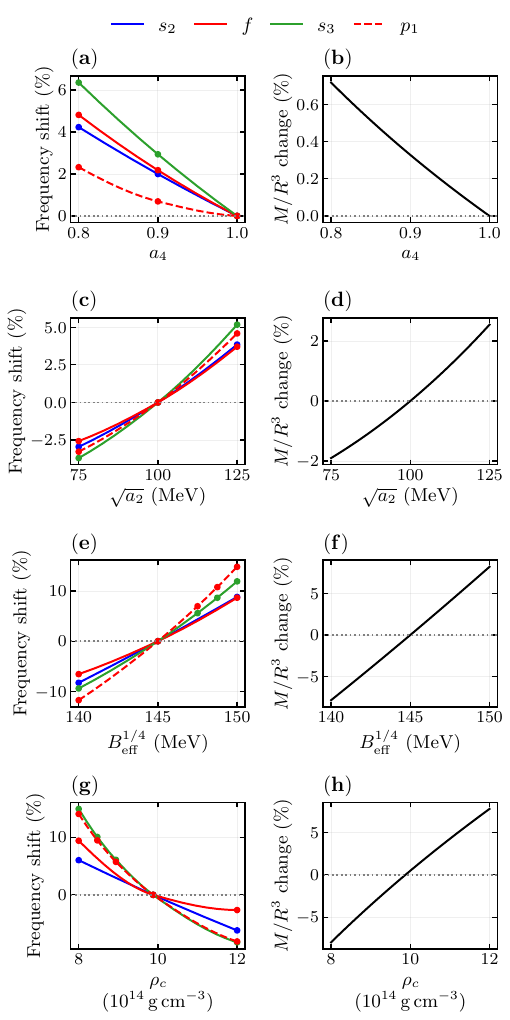}
    \caption{Percentage changes in mode frequencies~(left) and $M/R^3$~(right) relative to their values in the sheared baseline model. Each row varies one parameter while holding the others fixed: (a),(b)~$a_4$; (c),(d)~$\sqrt{a_2}$; (e),(f)~$B_{\rm eff}^{1/4}$; (g),(h)~central density.}
    \label{fig:parameter_dependence}
\end{figure}

In Fig.~\ref{fig:parameter_dependence}, we show how the mode frequencies and $M/R^3$ change as each parameter is varied, with all changes measured relative to the sheared baseline model. Reducing $a_4$ from 1 to 0.8 changes $M/R^3$ by less than $1\%$ but raises the $f$-mode frequency by about $5\%$ [Figs.~\ref{fig:parameter_dependence}(a) and~(b)]. Indeed, as stated earlier, the nearly coincident mass-radius curves in Fig.~\ref{fig:mass_radius_sequences}(a) correspond to appreciably different frequency spectra. Increasing either $\sqrt{a_2}$ or $B_{\rm eff}^{1/4}$ raises both $M/R^3$ and the $f$-mode frequency over the intervals shown in Figs.~\ref{fig:parameter_dependence}(c)--(f). Among the four modes shown, the $p_1$-mode has the smallest fractional response to $a_4$ but the largest response to $B_{\rm eff}^{1/4}$. Its strong response to the bag constant is consistent with a pressure mode's sensitivity to the bulk pressure and density profiles.

Increasing the central density gives the opposite trend, where all four mode frequencies decrease [Fig.~\ref{fig:parameter_dependence}(g)] while $M/R^3$ increases [Fig.~\ref{fig:parameter_dependence}(h)]. To interpret the $s$-mode shifts over this range of central densities, consider the shear wave speed at the center, where the background shear vanishes. Its square is $\mu/(\bar\rho + \bar p)$, where the shear modulus determines the restoring stress for a given shear strain and the enthalpy density sets the inertia of the moving matter. At a given gap, the shear modulus increases with central density, but the enthalpy density increases more rapidly. Shear waves therefore propagate more slowly at the center of the denser models, consistent with the downward shifts of the $s$-mode frequencies. However, this does not by itself determine them, as the shift of each global mode also depends on its displacement and on changes in pressure, density, and elastic stresses throughout the star.

Testing $a_2=0$ isolates the effect of shear modulus on the equilibrium. As shown in Sec.~\ref{subsec:eos}, setting $a_2=0$ gives $\bar\rho = 3\bar p + 4B_{\rm eff}$, independent of $a_4$, so at a given $B_{\rm eff}$ and $\rho_c$, changing $a_4$ leaves the unsheared star unchanged. With background shear, however, lowering $a_4$ at a given gap produces a small increase in both mass and radius. This follows from the shear modulus, since $\mu\propto\Delta^2/\sqrt{a_4}$ for a given $\bar p$ and $B_{\rm eff}$, so lowering $a_4$ increases the elastic stress produced by a given shear deformation. To test this explanation, we vary the gap as $\Delta\propto a_4^{1/4}$, which keeps $\mu(\bar p)$ fixed at every pressure. The sheared models then agree in mass, radius, and density and shear-modulus profiles. This confirms that, for $a_2=0$, the remaining dependence of the sheared equilibrium on $a_4$ at a given gap comes entirely from the shear modulus, while the bulk equation of state stays the same.

\section{Conclusions and discussion}
\label{sec:conclusions}

We provide the first general relativistic formalism for polar perturbations of elastic stars with background shear, using a quasi-Hookean equation of state to determine the equilibrium pressure anisotropy and the elastic response to perturbations. Two elastic stars with the same bulk equation of state and shear modulus law can have different masses and oscillation spectra at the same central density if they differ in background shear. For stars composed entirely of crystalline quark matter, we introduce an interpolation between sheared and unsheared equilibrium configurations and smoothly recover the polar perturbation equations for solid stars without background shear~\cite{Finn_1990, Kruger_2015, Gao:2025aqo} in the $\zeta\to 1$ limit. This limit provides a reference for identifying the effects of background shear, as the star remains elastic and supports $s$-modes while its equilibrium structure is independent of the pairing gap.

Background shear changes the stellar structure by much more than its direct contribution to the energy density might suggest. At the baseline gap of $\Delta = \unit[15]{MeV}$, the sheared star is about $3.5\%$ more massive than its unsheared counterpart, despite the fact that the shear energy density $\mu\mathcal S$ does not exceed $0.18\%$ of the total energy density. Most of the mass increase arises because the pressure anisotropy provides additional support against gravity, changing the equilibrium density and radius. The equilibrium response becomes stronger at larger pairing gaps since the shear modulus increases, allowing a greater pressure anisotropy to develop for a given shear deformation.

Background shear also changes the relative frequencies of quasinormal modes, with direct consequences for the interpretation of a stellar oscillation spectrum. At some larger pairing gaps, a sheared star has a higher mean density than its unsheared counterpart, yet neighboring modes can shift in opposite directions relative to their unsheared values. These opposite shifts clearly cannot be captured by a common mean-density rescaling, since neighboring modes respond differently to the same change in the background through their distinct displacement patterns and the elastic restoring stresses they generate. Following these displacements is also important for near-mode interactions. We find that as $p$- and $s$-mode branches approach and separate, their frequencies remain distinct, but the displacement pattern resembling the baseline $p$-mode transfers between branches, consistent with an avoided crossing. This exchange shows why a mode's position in the frequency spectrum does not by itself identify its character.

The frequency spacing between higher $s$-modes is set approximately by the inverse shear wave travel time across the elastic region. In our sheared models, this spacing grows approximately linearly with the pairing gap even as the mean density changes little. Identifying an $s$-mode sequence would provide evidence for an elastic region, but it would not by itself establish background shear because unsheared elastic matter also supports shear waves. Nevertheless, measuring the higher $s$-mode spacing could help constrain the shear modulus even when stellar models are difficult to distinguish through their masses and radii.

The framework developed here also provides a starting point for studying hybrid stars with an elastic quark core surrounded by a fluid hadronic envelope, which is a more realistic configuration if deconfined quark matter is restricted to the high-density interior. A fluid envelope can substantially reduce the influence of core elasticity on the static tidal deformability~\cite{Lau_2017}, motivating the search for other signatures in the oscillation spectrum. Extending our calculations to these stars will allow us to test whether frequency shifts, $s$-mode spacings, and avoided crossings stay sensitive to the core's elastic properties and background shear in the presence of a fluid envelope.

Our framework also provides an example of nonradial perturbations of anisotropic stars in which the anisotropic stress is determined self-consistently by the equation of state. The same equation of state applies beyond spherical geometry and requires no additional prescription for the dependence of the anisotropy on metric components (as in, e.g., Ref.~\cite{Bowers_1974}). It could therefore be interesting to compare our results with previous calculations of nonradial oscillations of anisotropic stars using phenomenological models~\cite{Doneva:2012rd, Mondal:2023wwo, Mondal:2025ixk, Lau:2024oik}. For example, although some $p$-modes were found to be unstable in anisotropic neutron stars with a phenomenological anisotropy model~\cite{Lau:2024oik}, we found no evidence of unstable modes for elastic quark stars in the present work.

Finally, our formalism for non-radial dynamical perturbations can be extended to other classes of perturbations to derive additional observables. For example, by specializing to static perturbations with $\omega=0$, one can compute the static tidal deformability of elastic stars; work along this direction is currently in progress. It would also be interesting to investigate rotational perturbations, which would enable the construction of slowly rotating elastic-star models and the extraction of their spin-induced multipole moments.

\begin{acknowledgements}
   K.Y. acknowledges support from NSF Grant PHY-2309066 and PHY-2339969.
   S.Y.L. acknowledges support from Montana NASA EPSCoR Research Infrastructure Development under Award No. 80NSSC22M0042, and NSF award No. PHY-2308415.
   The authors acknowledge the use of OpenAI's ChatGPT 5.6 to identify transcription errors in the symbolic expressions in our Mathematica notebooks, and to debug and optimize our numerical code.
\end{acknowledgements}

\section*{Data availability}

The data that support the findings of this article are openly available~\cite{data}.

\appendix

\section{Perturbed stress energy tensor} \label{app:perturbed_Tab}

In this appendix, we provide the explicit expressions of the perturbed stress energy tensor components of a quasi-Hookean solid star deformed from its static spherically symmetric background.
The Eulerian perturbation of Eq.~\eqref{eq:background_stress} is written as
\begin{align}
    \delta T^{ab} &= \delta \rho u^au^b + 2\rho \delta u^{(a} u^{b)} \nonumber\\
    &\quad + \sum_{\mu=\{r,\theta,\phi\}} \delta p_\mu e_\mu^a e_\mu^b + 2p_\mu \delta e_\mu^{(a} e_\mu^{b)}. \label{eq:perturb_stress_energy}
\end{align}
The perturbed quantities $\delta u^{a}$, $\delta e_\mu^{a}$, and $\delta n_\mu$ are determined by the perturbed orthogonality and eigenbasis constraints \cite{Karlovini_2007}:
\begin{align}
    g_{ab}u^au^b &= -1, \hspace{0.5cm}
    g_{ab}u^a e_\mu^b = 0; \hspace{0.5cm}
    g_{ab}e_\mu^ae_\nu^b = \delta_{\mu \nu}, \nonumber \\
    k_{ab}u^au^b &= 0, \hspace{0.75cm}
    k_{ab}u^a e_\mu^b = 0, \hspace{0.5cm}
    k_{ab}e_\mu^ae_\nu^b = n_\mu^2\delta_{\mu \nu}. \label{eq:constraints}
\end{align}
Here, $\delta_{\mu \nu}$ represents the Kronecker delta. The perturbed $\rho$ and $p_\mu$ are given by the thermodynamic relations
\begin{align}
    \delta \rho =& \sum_\mu (\rho+p_\mu) \frac{\delta n_\mu}{n_\mu}, \label{eq:perturb_rho} \\
    \delta p_\mu =& \sum_{\nu=\{r,\theta,\phi\}} \beta_{\mu, \nu}\frac{\delta n_\nu}{n_\nu},\label{eq:perturb_p}
\end{align}
where $\beta_{\mu, \nu} = n_\nu ({\partial p_\mu}/{\partial n_\nu})$. Also from $\Delta k_{ab} = 0$,
\begin{align}
    \delta k_{ab} = - \mathcal{L}_\xi k_{ab} = -\xi^c\nabla_c k_{ab}-k_{ac}\nabla_b \xi^c-k_{bc}\nabla_a \xi^c. \label{eq:perturb_k}
\end{align}

The perturbed number densities can be obtained by perturbing Eq.~\eqref{eq:constraints}:
\begin{align}
    \delta n_r/n_r =& -\left[\frac{e^{-\lambda}}{2} \delta g_{rr} + \partial_r \xi^r + \left(\frac{n_r^\prime}{n_r} + \frac{\lambda^\prime}{2}\right)\xi^r\right], \label{eq:dnr_nr}\\
    \delta n_\theta/n_\theta =& -\left[\frac{1}{2r^2} \delta g_{\theta\theta} + \partial_\theta \xi^\theta + \left(\frac{n_\theta^\prime}{n_\theta} + \frac{1}{r}\right)\xi^r\right], \label{eq:dnth_nth}\\
    \delta n_\theta/n_\theta =& -\bigg[\frac{1}{2r^2\sin^2\theta} \delta g_{\phi\phi} + \partial_\phi \xi^\phi + \left(\frac{n_\phi^\prime}{n_\phi} + \frac{1}{r}\right)\xi^r \nonumber\\
    &+ \cot\theta \xi^\theta\bigg]. \label{eq:dnph_nph}
\end{align}
The number density derivatives follow from Eq.~\eqref{eq:eom_z} and $n = n_r n_\perp^2$:
\begin{align}
    \frac{r n_r^\prime}{n_r} =& \frac{rz^\prime}{z} + e^{(\lambda-\tilde \lambda)/2} z - 1, \label{eq:dnr}\\
    \frac{r n_\perp^\prime}{n_\perp} =& e^{(\lambda-\tilde \lambda)/2} z - 1. \label{eq:dnt}
\end{align}

The perturbed stress energy tensor also explicitly follows from Eq.~\eqref{eq:perturb_stress_energy} and perturbed Eq.~\eqref{eq:constraints}:
\begin{align}
    \delta T_t{}^t=& -\delta \rho, \nonumber\\
    \delta T_\mu{}^\mu=& \delta p_\mu, \nonumber\\
    \delta T_t{}^\mu=& -(\rho +p_\mu) \partial_t \xi^\mu, \nonumber\\
    \delta T_r{}^\theta=&-(\rho+p_r)v_{\theta \perp r}^2\left[\frac{1}{z^2} \partial_r\xi^\theta+
    \frac{1}{r^2} \left(\delta g_{r\theta}+e^{\lambda }\partial_\theta\xi^r\right)\right],\nonumber\\
    \delta T_r{}^\phi=& -(\rho+p_r)v_{\phi\perp r}^2\left[\frac{1}{z^2} \partial_r\xi^\phi+
   \frac{1}{r^2 \sin^2\theta}\left(\delta g_{r\phi}+ e^{\lambda }\partial_\phi\xi^r\right)\right], \nonumber\\
   \delta T_\theta{}^\phi=& -(\rho+p_\theta)v_{\phi\perp\theta}^2\left[ \partial_\theta\xi^\phi+
   \frac{1}{\sin^2\theta}\left(\delta g_{\theta \phi} + \partial_\phi\xi^\theta\right)\right]. \label{eq:stress_energy_components}
\end{align}
Note that $\delta T_a{}^b = g_{ac}\delta T^{cb} + \delta g_{ac}T^{cb}$. The transverse wave speeds are defined as
\begin{align}
    (\rho + p_{\nu})v_{\mu\perp\nu}^2 = n_\nu^2\left(\frac{p_\nu-p_\mu}{n_\nu^2-n_\mu^2}\right). \label{eq:transverse_speed}
\end{align}

The above expressions are generic for perturbations satisfying Eqs.~\eqref{eq:perturb_stress_energy} and \eqref{eq:constraints}. We now apply the quasi-Hookean equation of state [Eq.~\eqref{eq:quasi_Hookean}] to obtain the longitudinal moduli and transverse speeds:
\begin{align}
    \beta_{A,A} &= \bar\beta +\frac{4}{3}\mu + \bigg\{{2\mu \mathcal S + 2\left(\Omega-\frac{1}{2}\right)\mu\chi} \nonumber\\
    &\quad +\mu \mathcal S \left[\Omega(\Omega-1)+\bar\beta \frac{d\Omega}{d\bar p}\right]\bigg\}. \label{eq:beta_t}\\
    \beta_{r,A} &= \bar\beta {-\frac{2}{3}\mu} + \bigg\{{-2\mu \mathcal S - \left(1+\Omega\right)\mu\chi} \nonumber\\ 
    &\quad +\mu \mathcal S \left[\Omega(\Omega-1)+\bar\beta \frac{d\Omega}{d\bar p}\right]\bigg\}, \label{eq:beta_rt}\\
    \beta_{A,r} &= \bar\beta {- \frac{2}{3}\mu} + \bigg\{{-2\mu \mathcal S + \left(2-\Omega\right)\mu\chi} \nonumber\\ 
    &\quad +\mu \mathcal S \left[\Omega(\Omega-1)+\bar\beta \frac{d\Omega}{d\bar p}\right]\bigg\}, \label{eq:beta_tr} \\
    \beta_{A,B} &= \bar\beta {- \frac{2}{3}\mu} + \bigg\{{2\left(\Omega-\frac{1}{2}\right)\mu\chi}  \nonumber\\
    &\quad +\mu \mathcal S \left[\Omega(\Omega-1)+\bar\beta \frac{d\Omega}{d\bar p}\right]\bigg\}. \label{eq:beta_tt}\\
    (\rho + p_r) v_{A\perp r}^2 &= \mu\left(1 + \frac{3}{2}\mathcal S - \frac{3}{2}\chi\right), \label{eq:vtr} \\
    (\rho + p_\perp) v_{A\perp B}^2 &= - \mu\left(1 + \mathcal S\right). \label{eq:vtt}
\end{align}
Note that
\begin{align}
    \beta_{A,A}-\beta_{A,B} = 2 \mu (1 + \mathcal S) = -2(\rho+p_\perp) v_{A\perp B}^2.
\end{align}
This condition must hold for Eq.~\eqref{eq:stress_energy_components} to preserve parity.

\section{Boundary conditions and exterior solution}
\label{app:boundary_conditions}

This appendix specifies the conditions that give physical solutions to the interior perturbation equations in Sec.~\ref{sec:perturbation}. The stellar center is a regular singular point of the six-dimensional first-order system, and regularity reduces the solution space to three linearly independent solutions. At the stellar surface, the solution is determined up to an overall normalization by imposing the boundary conditions corresponding to the vanishing of the normal stress and tangential stress. In the exterior of the star, the background spacetime is Schwarzschild, and polar perturbations are described by the Zerilli equation \cite{Zerilli_1970}. Zerilli's method is used to match the interior perturbations to the exterior solution at the surface, and quasinormal modes are identified by purely outgoing radiation at infinity.

\subsection{Regularity at the stellar center}
\label{subsec:regularity}

Since the perturbation equations contain terms proportional to inverse powers of $r$, they have a singular point at the stellar center, but the metric, displacement, and perturbations must still be smooth there. We therefore construct regular solutions by expanding the background and perturbation variables around $r=0$, then inserting the expansions into the six differential equations and three algebraic relations and requiring the coefficient of each power of $r$ to vanish.

Starting with the background, regularity requires $m(0) = 0$, $\lam(0) = \tilde\lam(0) = 0$, and $z(0) = 1$, so the star is isotropic at the center even if it is sheared elsewhere. We expand
\begin{align}
    e^\lam &= 1 + \lam_2r^2 + O(r^4), \label{eq:center_background_expansions_first} \\
    e^{\tilde\lam} &= 1 + \tilde\lam_2r^2 + O(r^4), \\
    e^\nu &= e^{\nu_0}\qty(1 + \nu_2r^2) + O(r^4), \\
    z &= 1 + z_2r^2 + O(r^4), \\
    \bar p &= p_0 + \bar p_2r^2 + O(r^4), \\
    p_r &= p_0 + p_{r2}r^2 + O(r^4), \\
    p_\perp &= p_0 + p_{\perp2}r^2 + O(r^4), \\
    \rho &= \rho_0 + \rho_2r^2 + O(r^4), \\
    \mu &= \mu_0 + \mu_2r^2 + O(r^4), \\
    \Omega &= \Omega_0 + \Omega_2r^2 + O(r^4), \label{eq:center_background_expansions_last}
\end{align}
where $p_0 = \bar p(0) = p_r(0) = p_\perp(0)$. We note that no particular material space metric has yet been imposed, and $\tilde\lam_2$ is the central coefficient produced by the chosen prescription for $\tilde\lam$. Defining
\begin{equation}
    \Delta\lam_2 \equiv \lam_2 - \tilde\lam_2,\quad\mathcal P_0\equiv(\rho_0 + p_0)\qty(p_0 + \frac{\rho_0}{3}),
\end{equation}
we can expand the background field equations to find the rest of the coefficients:
\begin{align}
    \lambda_2 &= \frac{8\pi}{3}\rho_0, \\
    \nu_2 &= 4\pi\qty(\frac{\rho_0}{3} + p_0), \\
    z_2 &= -\frac{9\bb_0\Delta\lam_2 + 24\pi\mathcal P_0}{10(3\bb_0 + 4\mu_0)}, \\
    \bar p_2 &= \frac{3\bb_0(\mu_0\Delta\lam_2 - 2\pi\mathcal P_0)}{3\bb_0 + 4\mu_0}, \\
    p_{r2} &= -2\mu_0z_2 - 2\pi\mathcal P_0, \\
    p_{\perp 2} &= -4\mu_0z_2 - 2\pi\mathcal P_0, \\
    \rho_2 &= \frac{\rho_0 + p_0}{\bb_0}\bar p_2, \\
    \mu_2 &= \frac{\mu_0\Omega_0}{\bb_0}\bar p_2, \\
    \Omega_2 &= \frac{d\Omega}{d\bar p}\eval_0\bar p_2,
\end{align}
where $\bb_0 = \bb(p_0)$. The corresponding shear scalar expansions are
\begin{align}
    \mathcal S &= \frac{2}{3}z_2^2r^4 + O(r^6), \\
    \chi &= -\frac{2}{3}z_2r^2 + O(r^4),
\end{align}
so $\mathcal S$ and $\mathcal S^2$ do not contribute through $O(r^2)$, while $\chi$ does. The additional quantities in the algebraic perturbation equations have the expansions
\begin{align}
    m &= \frac{4\pi}{3}\rho_0r^3 + O(r^5) \\
    Q &= \nu_2r^3 + O(r^5),
\end{align}
[where $Q$ is defined in Eq.~\eqref{eq:n_ell-Q}] and the required derivatives follow directly from Eqs.~\eqref{eq:center_background_expansions_first}--\eqref{eq:center_background_expansions_last}. These are the complete background expansions and substitutions we need to fully determine the perturbations through the first subleading order.

Moving to the perturbations, we now expand all nine radial perturbation amplitudes as
\begin{align}
    H_0 &= h_{00} + h_{02}r^2 + O(r^4), \label{eq:center_perturbation_expansions_first} \\
    H_1 &= h_{10} + h_{12}r^2 + O(r^4), \\
    H_2 &= h_{20} + h_{22}r^2 + O(r^4), \\
    K &= k_0 + k_2r^2 + O(r^4), \\
    W &= w_0 + w_2r^2 + O(r^4), \\
    V &= v_0 + v_2r^2 + O(r^4), \\
    X &= x_0 + x_2r^2 + O(r^4), \\
    T_1 &= t_{10} + t_{12}r^2 + O(r^4), \\
    T_2 &= t_{20} + t_{22}r^2 + O(r^4). \label{eq:center_perturbation_expansions_last}
\end{align}
After substituting Eqs.~\eqref{eq:center_background_expansions_first}--\eqref{eq:center_perturbation_expansions_last}, the leading-order equations leave $h_{00}$ and $v_0$ free and give 
\begin{align}
    w_0 &= -\ell v_0, \label{eq:center_leading_relation_1} \\
    t_{20} &= 2(\ell-1)\mu_0v_0, \\
    t_{10} &= -2\ell(\ell-1)\mu_0v_0, \\
    h_{20} &= k_0 = h_{00} + 32\pi\mu_0v_0, \\
    h_{10} &= \frac{2}{\ell+1}[h_{00} - 8\pi v_0(p_0 - 4\mu_0 + \rho_0)].
\end{align}
We note that although $x_0$ is the leading coefficient of $X$, it is not determined by the leading-order equations. At subleading order, we use $v_2$ as a third free central amplitude, after which $h_{00}$, $v_0$, and $v_2$ determine $x_0$ and all remaining coefficients. To state the result (somewhat) compactly, define 
\begin{align}
    \mathcal D_0 &\equiv 15\bb_0 + 8\mu_0,\\
    \mathcal Z_0 &\equiv 2\mu_0\Delta\lam_2 + 5p_{r2},\\
    \mathcal G_0 &\equiv 3(\ell+3)\bb_0 + (\ell + 9)\mu_0, \\
    \mathcal A_{22} &\equiv \frac{1}{2}\ell\lam_2v_0 - \frac{3v_0(3\bb_0\Delta\lam_2 - 4p_{r2})}{\mathcal D_0} + \frac{2(\ell-1)v_0\mu_2}{\mu_0}.
\end{align}
Here, we assume an elastic center, where $\mu_0,\bb_0\neq 0$, and require that $3\bb_0+4\mu_0$, $\mathcal D_0$, and $\mathcal G_0$ are all nonzero. For a mechanically stable material with $\mu_0,\bb_0>0$, these conditions hold automatically for $\ell\geq 2$. We note that the perfect fluid case $\mu_0 = 0$ has a lower-dimensional regular solution space and must be obtained from the corresponding expansion at the center for fluid.
The central value of the Eulerian pressure variable is
\begin{equation}
\begin{split}
 x_0&=
 \frac{3\bar\beta_0}
      {2e^{\nu_0}\mathcal D_0\mathcal G_0}
 \Big\{
 e^{\nu_0}
 \left[
 \mathcal N_X
 -12\ell(\ell+5)\mu_0v_0\mathcal Z_0
 \right] \\
 &\qquad\qquad\qquad +2(\ell+3)\omega^2\mathcal D_0v_0
   (\rho_0+p_0)
 \Big\},
 \label{eq:center_x0}
\end{split}
\end{equation}
where
\begin{widetext}
\begin{equation}
\begin{split}
 \mathcal N_X\equiv{}&
 (360-93\ell-132\ell^2-27\ell^3)
 v_0\bar\beta_0\mu_0\lambda_2
 +
 (192+8\ell-80\ell^2-24\ell^3)
 v_0\mu_0^2\lambda_2
 -
 6\ell(\ell+3)(3\ell-1)
 v_0\bar\beta_0\mu_0\tilde\lambda_2
 \\
 &-
 16\ell(\ell+3)
 v_0\mu_0^2\tilde\lambda_2
 -
 18\ell(\ell-1)(\ell+3)
 v_0\bar\beta_0\mu_0\Omega_0\Delta\lambda_2
 +
 4(\ell-1)(\ell+3)
 v_0\mathcal D_0\mu_0\nu_2
 +
 2(\ell+3)^2
 \mathcal D_0\mu_0\mathcal A_{22}
 \\
 &+
 4(\ell+1)(2\ell+3)
 \mathcal D_0\mu_0v_2
 +
 4(\ell+3)(1-\ell^2)
 v_0\mathcal D_0\mu_2
 -
 32\pi(\ell+9)
 v_0\mathcal D_0\mu_0^2
 +
 h_{00}\mathcal D_0
 \left[
 -(\ell+9)\mu_0
 +(\ell+3)(\rho_0+p_0)
 \right]
 \\
 &+
 24\ell(\ell+3)\left[
 2-\ell+(\ell-1)\Omega_0
 \right]v_0\mu_0
 p_{r2}.
 \label{eq:center_NX}
\end{split}
\end{equation}
Finally, we define
\begin{equation}
\begin{split}
    \Xi\equiv{}&
    \frac{3}{2}h_{00}
    +\frac{x_0}{\bar\beta_0}
    +48\pi\mu_0v_0
    -\ell(\ell+1)
    \left(\frac{1}{2}v_0\lambda_2+v_2\right)
    +\frac{6\ell v_0}{\mathcal D_0}\mathcal Z_0,
\end{split}
\end{equation}
and the following three combinations of the subleading differential equations
\begin{align}
\begin{split}
 \mathcal R_1&\equiv
 \frac{1}{\ell+1}
 \Big\{
 2\left[
 h_{00}-8\pi v_0(-4\mu_0+\rho_0+p_0)
 \right]
 \left[
 -(\ell+2)\lambda_2+\nu_2
 \right] 
 \\
 &\hspace{4cm}
 +16\pi(\ell+1)
 \left[
 (-2\mu_0+\rho_0+p_0)v_2
 +v_0(-2\mu_2+\rho_2+p_{\perp2})
 \right]
 \Big\},
\end{split} \label{eq:center_R1} \\
 \mathcal R_2&\equiv
 -4\pi\ell v_0(\rho_0+p_0)\lambda_2
 -\left(h_{00}+32\pi\mu_0v_0\right)\nu_2
 -32\pi\left(\mu_0v_2+v_0\mu_2\right) -8\pi\ell v_0(\rho_2+p_{r2})
 +\frac{8\pi}{\ell+3}(\rho_0+p_0)\Xi, \label{eq:center_R2}
 \\
 \mathcal R_3&\equiv
 2(h_{00}+16\pi\mu_0v_0)\nu_2
 +16\pi
 \left\{
 2v_0\mu_2
 +\mu_0
 \left[
 \mathcal A_{22}
 +(\ell+2)v_2
 -\frac{\Xi}{\ell+3}
 \right]
 \right\}
 +\frac{2\omega^2}{(\ell+1)e^{\nu_0}}
 \left[
 h_{00}-8\pi v_0(-4\mu_0+\rho_0+p_0)
 \right]. \label{eq:center_R3}
\end{align}
\end{widetext}
In terms of these quantities, the subleading coefficients take the compact form
\allowdisplaybreaks
\begin{align}
 h_{12}&=
 -\frac{1}{2(2\ell+3)}
 \left[
 (\ell+2)\mathcal R_1
 +2\mathcal R_2
 +\frac{\ell+4}{\ell+2}\mathcal R_3
 \right],
 \\
 \begin{split}
 h_{02}&=
 -\frac{1}{4(2\ell+3)}
 \big[
 \ell(\ell+1)\mathcal R_1 \\
 &\hspace{2.3cm} +2(\ell+3)\mathcal R_2
 +(\ell+9)\mathcal R_3
 \big],
 \end{split} \\
 k_2&=
 \frac{1}{2}
 \left[
 \mathcal R_1
 +\frac{\mathcal R_3}{\ell+2}
 +(\ell+3)h_{12}
 \right],
 \\
 h_{22}&=
 h_{02}+32\pi\left(\mu_0v_2+v_0\mu_2\right),
 \\
 w_2&=
 \frac{\Xi}{\ell+3},
 \\
 t_{22}&=
 \mu_0
 \left[
 \ell v_2+\mathcal A_{22}
 -\frac{\Xi}{\ell+3}
 \right],
 \\
 t_{12}&=
 \frac{4\mu_0x_0}{3\bar\beta_0}
 -\frac{\mathcal N_T}{(\ell+3)\mathcal D_0},
\end{align}
with
\begin{widetext}
\begin{equation}
\begin{split}
 \mathcal N_T={}&
 4\mathcal D_0\mu_0\Xi
 +(\ell+3)\Big\{
 9\ell(\ell+1)v_0\bar\beta_0\mu_0\lambda_2
 +\ell v_0\mu_0
 \left[
 -3(3\ell-7)\bar\beta_0+16\mu_0
 \right]\tilde\lambda_2
 -9\ell(\ell-1)v_0\bar\beta_0\mu_0\Omega_0
 \Delta\lambda_2
 \\
 &\quad
 +2\ell(\ell+1)\mathcal D_0\mu_0v_2
 +2\ell(\ell-1)v_0\mathcal D_0\mu_2
 -2\mathcal D_0\mu_0
 \left(
 h_{00}+32\pi\mu_0v_0
 \right)
 +12\ell v_0\mu_0
 \left[
 (\ell-1)\Omega_0-(\ell+1)
 \right]p_{r2}
 \Big\}.
\end{split}
\label{eq:center_NT}
\end{equation}
\end{widetext}
The coefficient $x_2$ enters at the next order, so it is not needed to initialize the six first-order equations. Equations~\eqref{eq:center_leading_relation_1}--\eqref{eq:center_NT} also ensure that the algebraically constructed functions $H_2$, $X$, and $T_1$ have regular expansions in Eqs.~\eqref{eq:center_perturbation_expansions_first}--\eqref{eq:center_perturbation_expansions_last}. Substituting the expansions back into the full perturbation system makes the leading and subleading coefficients of all nine equations vanish, which confirms that the three basis vectors $(h_{00},v_0,v_2) = (1,0,0)$, $(0,1,0)$, and $(0,0,1)$ span the full regular solution space at the center.

For numerical integration, the center is replaced by a small radius $r=\eps$, so the state vector in Eq.~\eqref{eq:state_vector} is initialized as
\begin{equation}
    \mb y(\eps) = \mqty(h_{10}+h_{12}\epsilon^2\\
    k_0+k_2\epsilon^2\\
    h_{00}+h_{02}\epsilon^2\\
    w_0+w_2\epsilon^2\\
    v_0+v_2\epsilon^2\\
    t_{20}+t_{22}\epsilon^2) + O(\eps^4).
\end{equation}
Then, each of the three initialized regular solutions is integrated outwards, while $H_2$, $X$, and $T_1$ are obtained from the algebraic relations at every $r$. An arbitrary regular interior solution is a linear combination of the three basis solutions, the coefficients of which are fixed (up to an overall normalization) by the traction conditions at the stellar surface, to which we now turn.

\subsection{Surface conditions and exterior matching}
\label{subsec:surface}

We next explain boundary conditions at the surface. Because the exterior is a vacuum, the tangential and normal components of the total traction must also vanish on the displaced surface. After removing the common harmonic factors, these conditions become
\begin{align}
    \qty[T_2 - e^{\lambda/2}p_\perp W]_{r=R} &= 0, \label{eq:tangential_traction} \\ 
    \qty[X + \frac{T_1}{r^2} - \frac{e^{-\lam/2}}{r}p_r'W]_{r=R} &= 0 \label{eq:normal_traction}.
\end{align}
The term proportional to $p_\perp W$ in the tangential condition accounts for the tilt in the surface normal due to the presence of background tangential pressure. The last term in the normal condition accounts for evaluating the background pressure at the displaced surface, as our $X$ is Eulerian. These two conditions follow from the continuity of the second fundamental form (extrinsic curvature) at the surface when there is no thin shell of stress-energy (see \cite{Karlovini:2003xi} for a derivation from the Israel junction conditions \cite{Israel_1966, Poisson_2004}).

For some given trial frequency $\omega$, let $\mb y^{(j)}(r)$ with $j=1,2,3$ denote the three independent regular solutions we described above. The general interior solution is then
\begin{equation}
    \mb y(r) = \sum_{j=1}^3c_j\mb y^{(j)}(r).
\end{equation}
At $r=R$, evaluating the left-hand sides of Eqs.~\eqref{eq:tangential_traction} and~\eqref{eq:normal_traction} for each basis solution forms a $2\times 3$ traction matrix, whose one-dimensional null space determines the coefficients $c_j$ up to overall normalization.

Outside of the star, the background is Schwarzschild with mass $M = m(R)$:
\begin{align}
    f(r)&\equiv 1-\frac{2M}{r} = e^\nu = e^{-\lam},\\
    r_* &= r + 2M\ln\qty(\frac{r}{2M}-1).
\end{align}
We then describe the polar metric perturbations by the Zerilli function $Z(r)$~\cite{Zerilli:1970wzz, Lindblom:1983ps}, which satisfies \cite{Zerilli_1970}
\begin{equation}
    \frac{d^2Z}{dr_*^2} + [\omega^2 - V_z(r)]Z = 0,
\end{equation}
where
\begin{equation}
 \begin{split}
 V_Z(r)={}&
 \frac{2f(r)}{r^3(n_\ell r+3M)^2}
 \Big[
 n_\ell^2(n_\ell+1)r^3
 +3n_\ell^2Mr^2
 \\
 &\hspace{3.0cm}
 +9n_\ell M^2r+9M^3
 \Big].
 \end{split}
 \label{eq:zerilli_potential}
\end{equation}
Once the interior solution is determined by the traction conditions, the two independent exterior initial conditions are most conveniently constructed from $H_1(R)$ and $K(R)$. Writing $Z'_* = dZ/dr_*$, the vacuum metric relations are
\begin{equation}
    K = gZ + Z'_*,\quad -r H_1 = hZ + kZ'_*,
    \label{eq:zerilli_metric_relations}
\end{equation}
where
\begin{align}
    g(r) &= \frac{n_\ell(n_\ell+1)r^2+3n_\ell Mr+6M^2}{r^2(n_\ell r+3M)}, \\
    h(r) &= \frac{-n_\ell r^2+3n_\ell Mr+3M^2}{(r-2M)(n_\ell r+3M)}, \\
    k(r) &= -\frac{r^2}{r-2M}.
\end{align}
Inverting Eq.~\eqref{eq:zerilli_metric_relations} gives the exterior initial conditions
\begin{align}
    Z(R) &= \frac{kK + rH_1}{gk - h}\eval_{r=R}, \label{eq:zerilli_surface_data_1} \\
    \frac{dZ}{dr} &= \frac{-hK - grH_1}{f(gk - h)}\eval_{r=R}. \label{eq:zerilli_surface_data_2}
\end{align}
Importantly, this transformation is regular for a stellar surface outside its Schwarzschild radius because $gk - h = -(n_\ell r + 3M)/(r-2M)\neq 0$ for $r>2M$. Conversely, the commonly used construction based on $H_0$ and $K$ divides by $\omega^2r^2 - (n_\ell + 1)M/r$ and is therefore singular at the frequency $\omega_{\rm sing}^2 = (n_\ell + 1)M/R^3$. Although the corresponding numerator vanishes in exact arithmetic, this is still numerically ill conditioned. The nonsingular $(H_1,K)$ transformation was already noted by Detweiler and Lindblom~\cite{Detweiler:1985zz}, but the traditional $(H_0,K)$ transformation is still widely used in stellar mode calculations. In the limit of zero background shear, we find that this numerical instability is inconspicuous for practical frequency resolutions, explaining why it is not emphasized in earlier unstrained elastic star works~\cite{Kruger_2015}. However, with background shear, a prominent nonphysical feature is produced when $\omega$ approaches $\omega_{\rm sing}$, so we use Eqs.~\eqref{eq:zerilli_surface_data_1}--\eqref{eq:zerilli_surface_data_2}. 

Starting from the initial conditions in Eqs.~\eqref{eq:zerilli_surface_data_1}--\eqref{eq:zerilli_surface_data_2}, we integrate the Zerilli equation to infinity $r_\infty$. With the time dependence $e^{i\omega t}$, the outgoing and incoming basis solutions have the asymptotic forms
\begin{widetext}
\begin{align}
 Z_{\rm out}&=e^{-i\omega r_*}
 \Bigg[
 1-\frac{i(n_\ell+1)}{\omega r}
 -\frac{n_\ell(n_\ell+1)}{2\omega^2r^2}
 +\frac{3iM}{2\omega r^2}
 \left(1+\frac{2}{n_\ell}\right)
 +O(r^{-3})
 \Bigg], \label{eq:zerilli_asymptotic_solutions_1} \\
 Z_{\rm in}&=e^{i\omega r_*}
 \Bigg[
 1+\frac{i(n_\ell+1)}{\omega r}
 -\frac{n_\ell(n_\ell+1)}{2\omega^2r^2}
 -\frac{3iM}{2\omega r^2}
 \left(1+\frac{2}{n_\ell}\right)
 +O(r^{-3})
 \Bigg]. \label{eq:zerilli_asymptotic_solutions_2}
\end{align}
\end{widetext}
We then decompose the Zerilli solution as $Z = A_{\rm in}(\omega)Z_{\rm in} + A_{\rm out}(\omega)Z_{\rm out}$ by matching $Z$ and $dZ/dr$ at $r_\infty$. In our numerical calculations, we use $r_\infty = \max(25/|\omega|,5R)$ and retain the terms in Eqs.~\eqref{eq:zerilli_asymptotic_solutions_1}--\eqref{eq:zerilli_asymptotic_solutions_2}. 

A quasinormal mode is a complex frequency satisfying the purely outgoing condition
\begin{equation}
    A_{\rm in}(\omega) = 0.
\end{equation}
In our $e^{i\omega t}$ convention, a stable (damped) mode has $\Im\omega>0$. The fluid and shear modes that we study in this work are long-lived, so we obtain their real frequencies by locating the narrow minima of $\log_{10}|A_{\rm in}|$ along the real-frequency axis.

As a check, we used Muller's method~\cite{muller1956method} to solve $A_{\rm in}(\omega) = 0$ in the complex frequency plane for all 14 modes in Fig.~\ref{fig:baseline_spectrum}(a). In each case, the real part of the complex frequency agrees with the corresponding estimate from the real axis to within $\unit[0.01]{Hz}$.

\section{QR decomposition}
\label{app:QR}

In this appendix, we provide details of the QR decomposition procedure that was used to solve the perturbation equations to extract oscillation frequencies.
Writing the basis matrix as $\mb Y = (\mb y^{(1)},\mb y^{(2)},\mb y^{(3)}$), we perform a QR decomposition as
\begin{equation}
    \mb D_R^{-1}\mb Y_i^- = \mb Q_i\mb R_i,\quad\mb Y_i^+ = \mb D_R\mb Q_i,
\end{equation}
where $\mb Y_i^-$ and $\mb Y_i^+$ denote the basis immediately before and after the $i$th reorthogonalization, and $\mb D_R\equiv\diag(1,1,1,R^2,R^2,1)$ is a scaling matrix that prevents the larger magnitudes of $W$ and $V$ from dominating while reorthogonalizing. The $6\times 3$ matrix $\mb Q_i$ has three orthonormal columns, and $\mb R_i$ is a $3\times 3$ upper-triangular matrix. We continue the integration with $\mb Y_i^+$, which spans the same regular solution space. 

At the surface, we find the null vector of the traction matrix defined in Appendix~\ref{app:boundary_conditions}, which gives the linear combination that satisfies the surface conditions in Eqs.~\eqref{eq:tangential_traction} and~\eqref{eq:normal_traction}. We choose the coefficient vector in the final orthogonal basis to have unit norm, so $\|\mb D_R^{-1}\mb y(R)\| = 1$ at each frequency. This normalization matters because $A_{\rm in}$ scales with the interior amplitude, so an arbitrary frequency-dependent scaling would alter the spectrum used for minimization. The selected state at the surface provides the exterior initial conditions and incoming-wave amplitude through the procedure described in Appendix~\ref{app:boundary_conditions}.

Due to the QR factorization used during integration, reconstructing the eigenfunctions requires some care. Let $\mb c_i$ be the coefficients after the $i$th reorthogonalization, with $\mb c_0$ referring to the initial center basis. The coefficients used within segment $i$ are then recovered by solving $\mb R_i\mb c_{i-1} = \mb c_i$ successively towards the center, starting from the surface coefficient vector. Combining these coefficients with the integrated basis on each interval gives a single continuous physical eigenfunction across the star.

\newpage 

\bibliography{refs}

\end{document}